\documentclass[pdflatex,sn-mathphys-num]{sn-jnl}%
\usepackage{graphicx}%
\usepackage{multirow}%
\usepackage{amsmath,amssymb,amsfonts}%
\usepackage{amsthm}%
\usepackage{mathrsfs}%
\usepackage[title]{appendix}%
\usepackage{xcolor}%
\usepackage{textcomp}%
\usepackage{manyfoot}%
\usepackage{booktabs}%
\usepackage{algorithm}%
\usepackage{algorithmicx}%
\usepackage{algpseudocode}%
\usepackage{listings}%
\usepackage{tikz}%
\usetikzlibrary{arrows.meta}%
\usepackage{siunitx}%
\usepackage{tabularray}%
\theoremstyle{thmstyleone}%
\newtheorem{theorem}{Theorem}%
\newtheorem{proposition}[theorem]{Proposition}%
\theoremstyle{thmstyletwo}%
\theoremstyle{thmstylethree}%
\usepackage{bm}
\usepackage{enumitem}
\usepackage{dsfont}
\usepackage{subcaption}
\newcommand{\Dt}{\mathrm{D}_t}
\newcommand{\Act}{\mathscr{A}}
\newcommand{\SpaceTimeIntegral}{\int_{t}\!\int_{\mathscr{V}(t)}}
\newcommand{\dxdt}{\mathrm{d}\bm{x}\mathrm{d}t}
\newcommand{\Lag}{\mathscr{L}}
\newcommand{\Ham}{\mathcal{H}}
\newcommand{\Bset}{\mathscr{B}}
\newcommand{\Xiset}{\Xi}
\newcommand{\Traj}{\bm{\Phi}}
\newcommand{\Id}{\mathbf{I}}
\newcommand{\Kin}{\mathscr{T}}
\newcommand{\Pot}{\mathscr{U}}
\newcommand{\Etot}{\mathcal{E}}
\newcommand{\Savg}{S_{\text{avg}}}
\newcommand{\Vavg}{V_{\text{avg}}}
\newcommand{\Hmax}{H_{\text{max}}}
\newcommand{\Hlim}{H_{\text{lim}}}
\newcommand{\vel}{\bm{u}}
\newcommand{\w}{\mathbf{w}}
\newcommand{\lliq}{\ell}
\newcommand{\sliq}{d}
\newcommand{\liq}{\mathrm{liq}}
\newcommand{\gas}{g}
\newcommand{\peff}{p_{\text{eff}}}
\newcommand{\peffL}{p_{\text{eff,L}}}
\newcommand{\peffR}{p_{\text{eff,R}}}
\newcommand{\ceff}{c_{\mathrm{f,eff}}}

\newcommand{\Adimsurf}{\mathfrak{a}}
\newcommand{\pth}[1]  {\left( #1 \right)}
\newcommand{\brck}[1]  {\left[ #1 \right]}
\newcommand{\acc}[1]{\left\{ #1 \right\}}
\newcommand{\pad}[2]{\frac{\partial{#1}}{\partial{#2}}}
\DeclareMathOperator{\grad}{\nabla}
\DeclareMathOperator{\dive}{\nabla\cdot}
\newcounter{subii}

\begin{document}
\title[Article Title]{A two-scale two-phase flow model for the separate-to-disperse phase transition in atomizing flows}
\author*[1,2]{\fnm{Ward} \sur{Haegeman}}\email{ward.haegeman@polytechnique.edu}
\author[2]{\fnm{Giuseppe} \sur{Orlando}}\email{giuseppe.orlando@polytechnique.edu}
\author[3]{\fnm{Samuel} \sur{Kokh}}\email{samuel.kokh@cea.fr}
\author[2]{\fnm{Marc} \sur{Massot}}\email{marc.massot@polytechnique.edu}
\affil*[1]{DMPE, ONERA, Universit\'e Paris-Saclay, Palaiseau F-91123, France}
\affil[2]{CMAP, CNRS, {\'E}cole polytechnique, Institut Polytechnique de Paris, Route de Saclay, Palaiseau 91120, France}
\affil[3]{Universit{\'e} Paris-Saclay, UVSQ, INRIA, CNRS, CEA, Maison de la Simulation, 91191, Gif-sur-Yvette, France}
\abstract{
An original two-scale, isothermal compressible two-phase flow model with surface tension is presented. The model allows for a unified description of the separate interface and disperse phase regimes. The inter-scale mass transfer terms, activated when the local curvatures exceed a physical and grid-independent length threshold, allow for the transition from the former regime, to the latter, through atomization. This mass transfer process is obtained through a pressure relaxation towards a modified Laplace law such that local curvatures do not exceed the prescribed threshold. It leads to a local and dissipative regularization of the large-scale interface, while retaining a sub-scale representation of the small-scale flow features. The backbone of the model is derived through the use of Hamilton's Stationary Action Principle. The source terms are derived such that the inter-scale mass transfer is dissipative for the extended thermodynamics, which includes the surface energies at both scales. The methodology that is developed allows for the derivation of a thermodynamically consistent model which admits a supplementary conservation law for the entropy and real characteristics. 
The mathematical properties of the obtained model pave the way for the development of robust numerical schemes and for conducting numerical simulations that confirm the capabilities and novelty of the proposed modelling approach.
}

\keywords{Two-phase flows, Two-scale modelling, Compressible flows, Variational Principles, Hyperbolic systems of conservation laws, Irreversible thermodynamics, Surface tension}

\maketitle

\section{Introduction}\label{sec:intro}

Many natural phenomena and industrial processes involve two-phase flows. Such flows can exhibit a high degree of complexity. Accordingly, in order to tackle their study, various regimes have been identified \cite{ishii:1975}. In the present contribution, we focus on the separate and disperse regimes. In the former, each phase occupies a large region of the domain, whereas in the latter, one of the phases appears as a large number of small inclusions within the other phase.  Appropriate models have been developed for each regime. However, many applications that are of interest involve two-phase flows in which several regimes occur simultaneously with transition from one to the other. Among such applications, we may refer to the injection of liquid fuel in combustion chambers where, near the nozzle, there is a separated flow of a liquid jet in a gas which, further downstream, gives way to a disperse flow in the form of a spray of liquid droplets \cite{providakis:2012,shinjo:2018}. 

In the separate interface regime, the sharp interface representation, and the associated interface capturing methods \cite{mirjalili:2017}, such as the Volume Of Fluid method \cite{hirt:1981}, or the Level-Set method \cite{sussman:1994}, are widely used. Alternatively, diffuse interface models \cite{brackbill:1992,saurel:1999,allaire:2002} avoid the potentially costly interface reconstruction algorithms of interface capturing methods by artificially thickening the interface. As such, they also allow to describe separate interface flows provided that the artificial thickness of the interface remains small compared to the flow structures.
However, for small-scale inclusions produced through atomization, the computational cost associated with these approaches becomes prohibitive and the grid does not allow to capture the full extent of the droplet-size distribution. This results in grid-dependent spray characteristics \cite{janodet:2022,hoarau:2024}. Furthermore, because the system formed by two Navier-Stokes equations separated by a transported sharp interface lacks an inherent physical breakup mechanism --- a limitation shared by the aforementioned approaches --- the grid convergence of these strategies can become mathematically ill-posed. Recently, this has lead to the development of a new generation of piercing algorithms for the interface capturing methods, which are independent of the grid-size and are used to trigger breakup \cite{chirco:2022}.

In the disperse regime, two classes of models have been developed: the Lagrangian particle models which track the evolution of individual droplets, or Eulerian models. Usually, Eulerian models are either derived via a kinetic description \cite{williams:1958}, followed by a method of moments \cite{burman:1995,laurent:2001,essadki:2018,fox:2020,loison:2025}, through phase averaging \cite{ishii:1975}, or the continuum theory of mixtures \cite{baer:1986,lhuillier:2013}, or finally through variational principles such as Hamilton's Stationary Action Principle \cite{geurst:1986,gavrilyuk:2002}. One of the main difficulties associated with the use of disperse regime models for the study of combustion chambers is that that they can only be used starting from quite a distance downstream of the nozzle, and that the initial particle distribution has to be provided by other means.

 A popular strategy is the development of two-scale approaches in which both the separate and the disperse regime can be accurately represented. In \cite{herrmann:2010,tomar:2010}, interface capturing and interface tracking methods have been coupled numerically with a Lagrangian representation of disperse inclusions. In \cite{letouze:2020,granger:2024}, Eulerian disperse models have been coupled with a multi-fluid separate interface solver. However, the transfer of information between models is quite challenging both theoretically and numerically. 
 In order to overcome these difficulties, and develop numerical tools that allow for accurate and convergent numerical simulations of the full atomization process, a unified model that describes both regimes and is suitable for mathematical analysis is required. 
  
A two-scale model has been presented in \cite{frederix:2021}, however its inter-scale transfer terms are explicitly related to a grid-size parameter and the model lacks thermodynamic consistency in the sense that it does not satisfy a second principle for an entropy. Constructing transfer mechanisms based on a grid-size forbids any mathematical analysis of the model. This limitation underlies the rationale for classifying such approaches as purely ``numerical models'' within the engineering community and it calls into question the very notion of grid convergence.

More recently, another two-scale approach has been proposed in \cite{loison:2024}. As for the previously discussed two-scale approaches, it relies on the use of multi-fluid models. Multi-fluid models are particularly well-suited for two-scale modelling as they allow for the treatment of separated regime flows through a representation of the interface as a thin and smooth transition region, while for the disperse regime, they allow for a mean description of the spray through variables characterizing the local droplet distribution, e.g. volume fraction, interfacial area density, etc. \cite{granger:2024,loison:2025}. The approach relies on the derivation of a two-scale model via the Stationary Action Principle \cite{eckart:1960,bretherton:1970}, by accounting for the energy contributions of each scale in the Lagrangian. An inter-scale mass transfer process is defined based on a balance of interfacial energy. This process is triggered when the local curvatures of the large-scale interface exceeds a given grid-independent threshold. However, the analysis of that model carried out in \cite{haegeman:2025,phd_Haegeman} reveals a thermodynamic mismatch between scales that leads to an additional contribution to the source term associated with an artificial phase change. Thus, so far, the derivation of a mathematically and thermodynamically consistent unified model has been out of reach, leading to modelling strategies, numerical methods and simulations, which lack an identified mathematical framework and thus have remained out of the mathematical community.

The present contribution concerns the derivation of a novel two-scale model capable of dealing with both liquid-gas interfaces for large-scale objects, and liquid droplets dispersed in a gas flow at a smaller scale. The model is fully compressible, includes surface tension at both scales and is thermodynamically consistent across scales. The modelling strategy bears similarity with the one used in \cite{loison:2024}. However, the refined modelling assumptions that we consider allows the derivation of a new model that is thermodynamically consistent across scales. We first derive the backbone of the model using the Stationary Action Principle. We then derive the inter-scale mass transfer terms in order to obtain a local, dissipative transfer that is purely geometrical and that is consistent with a pressure relaxation towards a modified two-scale Laplace law. A robust numerical method is also developed based on an operator splitting strategy and the use of appropriate numerical schemes for each sub-system. A two-dimensional test case demonstrates that the inter-scale mass transfer source terms filter out interface kinks, the curvature of which exceeds a prescribed threshold, resulting in a regularized large-scale interface. In this work, we restrict ourselves to the isothermal and single-velocity setting. The cross-scale thermodynamic consistency, achieved in the present work is the essential building block for the extension of the model to the non-isothermal and thermally out-of-equilibrium setting, i.e. each phase having its own temperature evolution, which will be developed in a future contribution \cite{haegeman:2025,phd_Haegeman}.  The proposed methodology allows for a unified description of different flow regimes via a single mathematical model which admits real characteristics as well as a supplementary entropy conservation law for which the source terms yield a signed production. As such, it aims to move toward overcoming the aforementioned limitations associated with the ``numerical models'' and paving the way for more mathematically oriented investigations, while also representing a novel and robust strategy for realistic applications.

The outline of the contribution is as follows. Sections \ref{sec:methodology} to \ref{sec:model} concern the derivation of the proposed model. First, the methodology is described in Sec. \ref{sec:methodology}, in particular we provide the variational framework that we use, we then describe the main ideas behind the three steps of the derivation. Section \ref{sec:two-scale_description} concerns the first two steps of the derivation. We construct a two-phase description for each scale which yields the Lagrangian and its associated constraints. Application of the variational principle then allows for the derivation of a two-phase model with co-existence of the phases at each scale, and of a two-scale Laplace law. Next, in Sec. \ref{sec:model}, we proceed with the third step of the derivation by modifying the two-scale Laplace law so as to obtain the two-scale model with dissipative inter-scale mass transfer source terms. The proposed numerical scheme and the test case chosen to demonstrate the model's capabilities, followed by the numerical results, are provided in Sec. \ref{sec:numerics}. In particular, the regularizing effect of the inter-scale mass transfer on the large-scale interface is demonstrated, along with its independence from grid parameters. Final remarks and conclusions are reported in Sec. \ref{sec:conclusions}, while Appendices \ref{app:small-scale_compressibility}, \ref{app:hyperbolicity}, \ref{app:two-scale thermodynamics}, and \ref{app:relax_algo} provide supplementary information concerning the small-scale modelling \eqref{app:small-scale_compressibility}, the hyperbolicity of the model \eqref{app:hyperbolicity} , the two-scale thermodynamics \eqref{app:two-scale thermodynamics}, and the numerical algorithm for the inter-scale mass transfer \eqref{app:relax_algo}.

\section{Modelling strategy and variational framework}\label{sec:methodology}

In this section, we describe the modelling methodology that we follow in order to derive the two-scale model as well as the variational framework used for the derivation of conservation laws.

The modelling strategy can be broken down into three main stages. First, we derive a reversible, i.e. non-dissipative, two-phase model that includes surface tension. To do so, we settle on an appropriate level of description of the two-phase mixture for each scale --- or rather for each regime, i.e. separate or disperse --- by choosing the variables and associated energies that we account for. This then allows the Lagrangian to be determined as the integral over the domain of the Lagrangian density $\Lag$ given by the difference between the kinetic energies and the remaining energies. The Action $\Act$ is then defined as the time-integral of the Lagrangian such that
\begin{equation}\label{eq:action}
 	\Act = \SpaceTimeIntegral \Lag \dxdt.
\end{equation}
Hereafter, we will refer to the Lagrangian density $\Lag$, simply as the Lagrangian. The model derived from \eqref{eq:action} is then obtained as a result of Hamilton's Stationary Action Principle \cite{herivel:1955,bretherton:1970,bedford:1978,geurst:1986,gavrilyuk:2011} which reads
\begin{equation}\label{eq:stationary_action}
\delta\Act = 0,
\end{equation}
i.e. the equations of motion are obtained as critical points of the Action in a sense that will be specified below. Here we consider a single-velocity multi-fluid description for the mixture and therefore only a single family of trajectories to define the variations leading to \eqref{eq:stationary_action}. As the variational principle is strongly connected to the Lagrangian formulation of the equations, the derivation of multi-velocity mixture models is much more challenging \cite{bedford:1978,burtea:2024,haegeman_RelVel:2025,haegeman_AllTopology:2025}. Also, here we will derive mixture models in the multi-fluid formulation, however, variational principles can also be used to derive two-phase models with moving interfaces \cite{burtea:2026}.

Among the equations derived through this process is the pressure equilibrium given by the Laplace law in the presence of surface tension. It consists in an algebraic equation imposing the pressure jump between the phases depending on the local interface geometry. In particular, as the expression of the Laplace law is well-known for both separate and disperse regimes, it provides a means to validate the choice of energy functionals and variational constraints imposed in the Stationary Action Principle.

The second stage of the derivation consists in a modification of the space of admissible variations in the Stationary Action Principle in order to impose a new constraint which replaces the algebraic pressure equilibrium by a time evolution equation on the volume fraction. As the energies used in the Lagrangian remain identical, the ensuing out-of-equilibrium model is strongly connected to the one obtained during the first stage. This connection results not only from the similarities between the two sets of equations, but also from the fact that the new model can be equipped with a dissipative relaxation process, which drives the system back to equilibrium. 

The dissipative nature of this relaxation process is ensured by the variational framework as both models admit a supplementary conservation law for the Hamiltonian $\Ham$, which plays the role of an entropy extension \cite{chen:1994,bouchut:2004}. The Hamiltonian $\Ham$ corresponds to the total energy of the system and is defined as a partial Legendre transform of the Lagrangian $\Lag$. 

Formally, the first model is then recovered as an asymptotic limit of the out-of-equilibrium model with dissipation. The core idea of this stage mirrors established practice in the multi-fluid community, where single-pressure models emerge as asymptotic limits of two-pressure models under relaxation \cite{kapila:2001,chanteperdrix:2002,saurel:2009,pelanti:2014}, such as the Baer-Nunziato model \cite{baer:1986}.

Recasting the Laplace equilibrium as the outcome of a dissipative process --- rather than a mere algebraic equation --- enables a consistent modification of this very equilibrium in the third stage. We do so by introducing a length threshold that bounds the local curvatures allowed at the large scale of the interface. This modified relaxation then needs to be accompanied with inter-scale mass transfer and other source terms in order to tear off the local interface kinks, which reach the curvature threshold. These terms correspond to the atomization process and yield the scale-separation between a regularized large-scale interface and the dispersed inclusions.
Since altering the relaxation process can impacts its dissipative structure, we derive expressions for the atomization source terms to recover a new dissipative structure.\\

We now present the Stationary Action Principle framework that has been developed in \cite{haegeman_GenSAP:2025}, and that we use in what follows. We assume complete local kinematic equilibrium, i.e. that the liquid, at both scales, and the gas share the same velocity field. We consider a generic Lagrangian $\Lag$ with the following dependencies,
\begin{equation}
\Lag \equiv \Lag\pth{\rho,\vel, (b_i,\nabla b_i)_i, (\xi_j,\nabla\xi_j,\Dt\xi_j)_j},
\end{equation}
where $\vel$ represents the common fluid velocity field while $\rho$ corresponds to a mass density field of fluid particles transported by the velocity. The Lagrangian is also assumed to depend on two additional types of fields. First, a set $\Bset=\acc{b_i,\; i=1,\ldots,n}$ of variables that are transported by the flow --- these remain constant along fluid particle trajectories --- and second, a set $\Xiset=\acc{\xi_j,\; j=1,\ldots,m}$ of \textit{independent} variables. The Lagrangian is then allowed to depend on these additional fields, as well as on their space and time derivatives. The dependence on time derivatives is expressed through the material derivatives, $\Dt\bullet = \partial_t\bullet + \vel\cdot\nabla\bullet$, which is more suitable to obtain frame-invariant systems, and is only specified for the \textit{independent} variables as $\Dt b_i=0$, by definition.

For convenience, we employ fixed Eulerian coordinates here. However, the variational principle is based on an underlying Lagrangian description that must be taken into account. To do so, one can add supplementary terms to the Lagrangian called Lin's constraints and which act as Lagrange multipliers associated with the Lagrangian coordinates and fluid particle trajectories \cite{bretherton:1970}. Alternatively, and this is the approach we follow, one can directly parametrise the variations of the various Eulerian fields through the variation of a Lagrangian fluid trajectory. Introducing the fluid trajectory $\hat{\Traj}$ such that $\bm{x}=\hat{\Traj}(t,\bm{X})$, where $\bm{x}$ and $\bm{X}$ are the Eulerian and Lagrangian coordinates respectively, we have that the Lagrangian velocity, density and transported fields write $\hat{\vel}=\partial_t\hat{\Traj}(t,\bm{X})$, $\hat{\rho} = \hat{\rho}(0,\bm{X})\det^{-1}(\partial_{\bm{X}}\hat{\Traj})$, and $\hat{b}_i=\hat{b}_i(0,\bm{X})$. The Stationary Action Principle in Lagrangian form then corresponds to determining the critical points of $\Act\equiv\Act[\hat{\Traj},\xi_1,\ldots,\xi_m]$, in the sense of Gateaux derivatives and yields the Lagrangian form of the system \cite{burtea:2024}. In order to only consider Eulerian fields, we derive the perturbations for the different flow fields in terms of Eulerian coordinates \cite{bretherton:1970}, this yields
\begin{subequations}
\begin{align}
\delta\vel &= \Dt\pth{\delta\Traj} - \pth{\partial_{\bm{x}}\vel}\delta\Traj ,\\
\delta \rho &= -\nabla\cdot\pth{\rho\delta\Traj},\label{eq:SAP_delta_rho}\\
\delta b_i &=  - \pth{\delta\Traj}^\top \nabla b_i,\label{eq:SAP_delta_bi}
\end{align}
with $\delta\Traj$ the Eulerian perturbation of the fluid particle trajectories. The \textit{independent} variables are not directly related to the fluid particle trajectories and therefore they have their own variations $\delta\xi_j$ which are independent of $\delta\Traj$. Commuting the space and time derivatives with the $\delta$ operator, we obtain the remaining variations
\begin{align}
\delta\pth{\Dt\xi_j} &= \Dt\pth{\delta\xi_j} + \pth{\nabla\xi_j}^\top\delta\vel,\\
\delta\pth{\nabla\xi_j} &= \nabla\pth{\delta\xi_j},\\
\delta\pth{\nabla b_i} &= \nabla\pth{\delta b_j}.
\end{align}\label{eq:SAP_deltas}
\end{subequations}
Application of the Stationary Action Principle \eqref{eq:stationary_action}, with independent variations $\delta\Traj$ and $\delta\xi_j$, that are assumed to vanish at the space-time boundaries, then yields a generic system \cite{haegeman_GenSAP:2025}, which reads,
\begin{subequations}
\begin{align}
\Dt b_i & = 0, \qquad i=1,\ldots,n, \label{syst:generic_SAP_bi}\\
\partial_t\rho + \nabla\cdot\pth{\rho\vel} & = 0, \label{syst:generic_SAP_rho} \\
\partial_t\bm{K} + \nabla\cdot\pth{\bm{K}\otimes\vel + \bm{\Pi}} & = \bm{0},\label{syst:generic_SAP_K} \\
\partial_t\mathscr{M}_j + \nabla\cdot\pth{\mathscr{M}_j\vel + \bm{D}_j} - \dfrac{\partial\Lag}{\partial\xi_j} & = 0, \qquad j=1,\ldots,m. \label{syst:generic_SAP_Mj}
\end{align}\label{syst:generic_SAP}\\
\end{subequations}
Here \eqref{syst:generic_SAP_K} and \eqref{syst:generic_SAP_Mj} are the Euler-Lagrange equations corresponding to variations $\delta\Traj$ and $\delta\xi_j$ respectively, while \eqref{syst:generic_SAP_rho} and \eqref{syst:generic_SAP_bi} are simply the constraints adjoined to the system and parametrized through \eqref{eq:SAP_delta_rho} and \eqref{eq:SAP_delta_bi}. The notations used in \eqref{syst:generic_SAP} are defined as follows. The generalized moment $\bm{K}=(\partial_{\vel}\Lag)^\top$ satisfies a conservation law owing to the Lagrangian's translational invariance. The generalized pressure tensor $\bm{\Pi}$ is defined by
\begin{equation}
\bm{\Pi} = -\pth{\rho\partial_{\rho}\Lag-\Lag}\Id - \sum_{i=1}^{n}\nabla b_i\otimes\bm{B}_i - \sum_{j=1}^{m}\nabla\xi_j\otimes\bm{D}_j,
\end{equation}
with $\bm{B}_i =(\partial_{\nabla b_i}\Lag)^\top$, $\bm{D}_j = (\partial_{\nabla \xi_j}\Lag)^\top$ and $\Id$ the identity tensor. The dynamics related to the \textit{independent} variables is defined through \eqref{syst:generic_SAP_Mj} with $\mathscr{M}_j = \partial_{\Dt\xi_j}\Lag$. As the Lagrangian has no explicit dependence on the time variable $t$, the generic system \eqref{syst:generic_SAP} satisfies a supplementary conservation law for its Hamiltonian $\Ham$, which reads
\begin{equation}
\partial_t\Ham + \nabla\cdot\bigg(\Ham\vel + \bm{\Pi}^\top\vel + \sum_{j=1}^{m}\bm{D}_j\Dt\xi_j\bigg) = 0.\label{eq:hamiltonian_eq}
\end{equation}
The Hamiltonian corresponds to the total energy of the system, it is defined as the partial Legendre transform of the Lagrangian with respect to the dynamical variables, which are the fluid velocity $\vel$ and the material derivatives $\Dt\xi_j$ of the independent variables, i.e.
\begin{equation}
\Ham = \bm{K}^\top\vel + \sum_{j=1}^{m}\mathscr{M}_{j}\Dt\xi_j - \Lag.
\label{eq:hamiltonian_def}
\end{equation}
In practice, the Lagrangian is strictly convex with respect to the velocity $\vel$. Strict convexity with respect to $\Dt\xi_j$ is not always guaranteed. It is, for instance, the case when modelling bubbly-flow with micro-inertia \cite{gavrilyuk:2002}. In other cases, the \textit{independent} variables represent Lagrange multiplier to impose non-integrable constraints, then the Lagrangian $\Lag$ may be linear in $\Dt\xi_j$, see for instance \cite{haegeman_GenSAP:2025,haegeman_RelVel:2025}. In this degenerate case, the Hamiltonian \eqref{eq:hamiltonian_def} no longer depends on the corresponding terms. This is natural as even though the Lagrangian can contain non-physical energy contributions due to constraints, the Hamiltonian contains only the physical energy contributions.

The framework presented here corresponds to a master system derived from a generic Lagrangian with the necessary dependencies for our purposes. The proofs for the derivation of the generic system \eqref{syst:generic_SAP} and the conservation of the Hamiltonian \eqref{eq:hamiltonian_eq} may be found in \cite{haegeman_GenSAP:2025,phd_Haegeman} where the framework has been presented.\\

The Lagrangian is classically defined as the difference between the kinetic energies of the system and its potential energies --- which includes the thermodynamic energy potentials --- and eventually additional terms related to constraints. In this work, we will consider only isothermal fluid models and thus the appropriate thermodynamic potential is the Helmholtz free energy $f$ \cite{callen:1985}, defined by
\begin{equation}
\mathrm{d}f = -s\mathrm{d}T - p\mathrm{d}\rho^{-1}.
\end{equation}
where $T$ and $p$ are respectively the temperature and pressure, while $s$ is the specific entropy. The free energy may also be obtained as the partial Legendre transform of the internal energy potential with respect to the specific entropy. As all temperatures will be assumed constant, we will omit them from the free energy's dependencies and simply write $f\equiv f(\rho)$.

Consequently, the Hamiltonian \eqref{eq:hamiltonian_def} represents the total free energy of the system, instead of the usual total energy. Moreover, in the isothermal setting, the total free energy equation plays the role of mathematical entropy. As such, the second principle of thermodynamics, which dictates that dissipative effects must induce a signed entropy production, dictates a signed total free energy production. The physical intuition as to why the total free energy plays the role of the entropy results from the fact that the isothermal fluid setting is obtained from the non-isothermal setting with Fourier heat conduction in the limit of infinite conductivity. The mathematical proof that it transfers the entropy's role to the total free energy may be found in \cite{serre:2010}.

\section{Derivation of a model with co-existence of two-scales}\label{sec:two-scale_description}

We now dive into the first step of the modelling methodology and start with the physical set-up. We consider a multi-fluid mixture of gas and liquid comprising large-scale liquid structures --- assumed to be bubble-free --- and small-scale liquid droplets carried by the gaseous phase. The volume fraction of the gas is denoted $\alpha_\gas$, while the volume fraction of the liquid is given by $\alpha_\liq = 1 - \alpha_\gas$. In line with our classification of liquid structures, the liquid's volume fraction is decomposed into the volume fraction of the large-scale liquid structures $\alpha_\lliq$, and that of the droplets $\alpha_\sliq$, such that $\alpha_\liq = \alpha_\lliq + \alpha_\sliq$. Similarly, for a given phasic quantity $\phi$, we will denote $\phi_\gas$, $\phi_\lliq$ and $\phi_\sliq$, the corresponding quantity associated with the gas, large-scale liquid and droplets respectively. The quantity $\phi_\liq$ will then denote the corresponding quantity for the liquid as a whole, and will be defined either as the sum $\phi_\liq=\phi_\lliq + \phi_\sliq$ --- as for the volume fractions --- or as their common value when $\phi_\sliq = \phi_\lliq$, as will be specified. Since we assume no bubbles within the liquid structures, no such notation system is required for gaseous quantities, which carry only the subscript $\gas$.

Denoting $\Kin$ and $\Pot$ the kinetic and potential energy densities respectively, the Lagrangian is given by $\Lag = \Kin - \Pot$. The kinetic energy being the sum of the kinetic energy of the gas and liquid at both scales, and owing to the kinematic equilibrium assumption, we have
\begin{equation}
\Kin =\frac{1}{2}m_{\gas}\vel^2 + \frac{1}{2}m_{\sliq}\vel^2 + \frac{1}{2}m_{\lliq}\vel^2   =  \frac{1}{2}\rho\vel^2.
\end{equation}
Here, $m_\flat= \alpha_\flat \rho_\flat$ and $\rho_\flat$ denote the effective mass and density respectively of each component, with $\flat=\gas,\lliq,\sliq$. The total density is given by $\rho = m_\gas + m_\lliq + m_\sliq$.

For the potential energy, several energy contributions, associated with various phenomena, may be considered according to the desired level of description. Here, as our goal is to develop a model in which droplets may be torn from the large-scale liquid interface, the capillary energy due to surface tension will play an essential role and must be considered. Moreover, aiming for a compressible model, the thermodynamic energies also need to be accounted for through the free energy potentials owing to the isothermal assumption as discussed in the previous section. Other energies may also be considered to account for related phenomena, such as turbulent or pseudo-turbulent kinetic energies \cite{haegeman_RelVel:2025}, micro-inertia \cite{gavrilyuk:2002}, or sub-scale droplet oscillations \cite{loison:2025}. However, we do not include these additional effects here and restrict ourselves to the energies strictly required for our purposes. It then results that the potential energy is given by
\begin{equation}
\Pot =  m_\gas f_\gas + m_\lliq f_\liq + m_\sliq f_\liq + \Pot_{\sigma}^{(\gas-\lliq)} + \Pot_{\sigma}^{(\gas-\sliq)},\label{eq:potential_energy}
\end{equation}
where $\Pot_{\sigma}^{(\gas-\lliq)}$ and $\Pot_{\sigma}^{(\gas-\sliq)}$ denote the capillary energy carried by the interface between the gas and the liquid, at the large and small scale respectively.

We make the fundamental assumption that the liquid's thermodynamic properties are continuous across scales. This means that wherever large-scale liquid structures and droplets are both locally present in our multi-fluid mixture --- meaning in the vicinity of the large-scale interfaces where atomization occurs --- we assume that $\rho_\sliq = \rho_\lliq$. In particular, we denote by $\rho_\liq$ their common value. As, in this work, the specific free energy is a function of density only, we have $f_\lliq = f_\sliq$ and thus it is denoted $f_\liq$ in eq. \eqref{eq:potential_energy}. In particular, it results that not only the large-scale liquid, but also the droplets, are described as a compressible fluid. Using a simplified model, we show in Appendix \ref{app:small-scale_compressibility} that within the current modelling setting, the compressibility of the droplets does not have an important impact of the propagation of pressure waves. Such a property is essential since in the disperse regime sound waves propagates via the continuous gas phase and not via the droplets \cite{saurel:2017}.

It now remains to determine an appropriate representation of surface tension for each scale that will allow us to include the capillary energies in a global thermodynamic description of the system. Several diffuse interface models with a thermodynamic description of surface tension have been developed over the years. In these models the free energy is allowed to depend on a gradient and additional parameters which determine the interface thickness. For instance, in the van der Waals description of surface tension for liquid-vapour flows \cite{vanderwaals:1893}, the free energy depends on the density gradient and yields the Korteweg-type models. Such models can be derived through Hamilton's Stationary Action Principle \cite{gavrilyuk:1996}, or relying on a Kinetic Theory approach \cite{giovangigli:2020}. Another approach is given by the phase-field models, such as the Cahn-Hilliard model, where a phase field variable's gradient contributes to the free energy. However, these models have been developed for the single-fluid context and aim at describing the internal structure of the interface. Indeed, from a physical point of view, fluid interfaces have a non-zero thickness across which fluid properties vary rapidly but smoothly between their value within the bulk of each phase. The width of this transition layer is typically of the order of a few tens of angstroms when the fluids are far below critical conditions as is the case in most applications. As this length scale is much smaller than the characteristic size of any of the flow structures or pure phase regions, the interface is generally assumed to be a sharp discontinuity with prescribed jump conditions. For the interface capturing methods, these jump conditions act as boundary conditions between the fluid domains. In doing so, one however loses the thermodynamic description of surface tension which then acts simply as a mechanical force carried by a Dirac delta function having the interface as support.

One way to recover a thermodynamic description of surface tension is then to artificially thicken the interface so that its thickness is sufficiently large to be captured at the aimed resolution scales, while remaining sufficiently thin compared to size of the flow structures. This may be done using the diffuse interface models for surface tension, which we described just previously, as the interface thickness is among the parameters of thermodynamic potential. However, as this parameter also defines fluid properties such as the surface tension coefficient, other parameters must be adjusted accordingly, which ultimately may alter the behaviour of the fluids \cite{jacqmin:1999,jamet:2001}.

Alternatively, in the Continuum Surface Force approach \cite{brackbill:1992}, one considers a smooth approximation of the interface Dirac delta function over a small transition layer. This approach has then been reformulated into the Continuum Surface Stress approach in order to account for surface tension via a stress tensor and so as to recover conservative equations, first for incompressible flows \cite{lafaurie:1994,gueyffier:1999}, and later for compressible flows \cite{perigaud:2005}. This reformulation then recovers a thermodynamic description of surface tension as one needs to modify the definition of the total energy to obtain a conservation law by including the surface energy term $\sigma|\nabla\alpha_{\lliq}|$.
The Continuum Surface Stress approach is naturally compatible with the multi-fluid modelling approach as they also spread out interfaces over a thin transition layer. Moreover, adding this new energy contribution to the Lagrangian used for the derivation of standard multi-fluid models, allows the derivation of the surface stress tensor by Stationary Action Principle \cite{schmidmayer:2017}. Consequently, for our purposes, we choose  
\begin{subequations}
\begin{equation}
\Pot_{\sigma}^{(g-\lliq)} = \sigma|\nabla\alpha_{\lliq}|.\label{eq:Upot_surface_tension_large}
\end{equation}
As the small-scale droplets have a characteristic size which is smaller than the scales we wish to describe, they are unfit for the Continuum Surface description, or as a matter of fact, for any surface tension description technique we mentioned. Consequently, we set
\begin{equation}
\Pot_{\sigma}^{(g-\sliq)} = \sigma\Sigma_\sliq,
\end{equation}
where $\Sigma_\sliq$ represents to local sub-scale interfacial area density associated with the droplets and which we have to model explicitly.
\end{subequations}

Several interfacial area density equations have been proposed for disperse flows \cite{ishii:1975,vallet:2001,chesnel:2011,granger:2024}. These often contain terms to account for diffusion of the interfacial area density due to mixing and turbulence. Not taking these effects into account at this stage, we consider the interfacial area density evolution proposed in \cite{lhuillier:2004}, which reads
\begin{equation}
\partial_t\Sigma_\sliq + \nabla\cdot\pth{\Sigma_\sliq \vel} = \frac{2}{3}\Sigma_\sliq \nabla\cdot\vel + \frac{2}{3}\Sigma_\sliq \frac{\Dt\alpha_{\sliq}}{\alpha_\sliq},\label{eq:IAD_model}
\end{equation}
as we also neglect coalescence and fragmentation at this stage.
Its left-hand side corresponds to the conservation of the interfacial area density, while its two right-hand side terms account for interfacial area density production or destruction due to flow compressibility and droplet dynamics.

On a more practical note, eq. \eqref{eq:IAD_model} is also used as it can be recast as a transport equation, $\Dt z_\sliq=0$, for the auxiliary variable $z_\sliq=\rho_{\sliq}^{2/3}\Sigma_\sliq / \rho$ similarly as to what has been proposed in \cite{phd_DiBattista}, and thus this equation will correspond to a constraint which we may easily account for in the Stationary Action Principle framework.

Finally, the two-scale two-phase Lagrangian we consider reads
\begin{equation}
\Lag = \frac{1}{2}\rho\vel^2 - (m_\lliq + m_\sliq)f_\liq\pth{\rho_\liq} - m_\gas f_\gas\pth{\rho_\gas} - \sigma|\nabla\alpha_\lliq| - \sigma\Sigma_\sliq ,\label{eq:two_scale_lagrangian}
\end{equation}
and the associated constraints are the mass conservation constraints for each component
\begin{equation}
\partial_t m_\flat + \nabla\cdot\pth{m_\flat\vel} = 0, \qquad \flat=\gas,\lliq,\sliq,
\end{equation}
complemented by the interfacial area density equation \eqref{eq:IAD_model}.

Introducing the mass fractions $Y_\flat = m_\flat/\rho$, with $\flat=\gas,\lliq,\sliq$, we have that the Lagrangian may be defined as a functional of the following independent variables
$\Lag \equiv \Lag\pth{\rho,\vel,Y_\lliq, Y_\sliq, z_\sliq, \alpha_\lliq}$.

Indeed, owing to the assumption of continuity of thermodynamic properties across scales, we impose $\rho_\sliq=\rho_\lliq$, and consequently, we have
\begin{equation}
\alpha_\sliq = \alpha_\lliq Y_\sliq / Y_\lliq, \label{eq:alpha_d_closure}
\end{equation}
from which it follows that $\alpha_\liq = \alpha_\lliq + \alpha_\sliq$ is a function of $\alpha_\lliq$ and the mass fractions. We then also have that $\rho_\flat = \rho Y_\flat / \alpha_\flat$, for $\flat=\gas,\lliq,\sliq$, and finally $\Sigma_\sliq = \rho z_\sliq / \rho_{\sliq}^{2/3}$.

We may then apply the generic Stationary Action Principle framework \eqref{syst:generic_SAP}, presented in the previous section, where the set of transported variables is $\Bset = \acc{Y_\lliq, Y_\sliq, z_\sliq}$, and accounts for the mass conservation constraints and the interfacial area density equation, while the independent variable $\Xiset = \acc{\alpha_\lliq}$ will provide the Laplace pressure equilibrium condition. The resulting system of conservation laws reads
\begin{subequations}
\begin{align}
\Dt z_\sliq & = 0,\label{syst:two_scale_equilibrium_z_eq}\\
\partial_t m_\gas + \nabla\cdot\pth{m_\gas \vel} & = 0,\\
\partial_t m_\lliq + \nabla\cdot\pth{m_\lliq \vel} & = 0,\\
\partial_t m_\sliq + \nabla\cdot\pth{m_\sliq \vel} & = 0,\\
\partial_t\pth{\rho\vel} + \nabla\cdot\pth{\rho\vel\otimes\vel + \peff\Id -\sigma\bm{\Omega}} & = \bm{0},\label{syst:two_scale_equilibrium_vel_eq}
\end{align}\label{syst:two_scale_equilibrium}
and is adjoined with the pressure equilibrium condition 
\begin{equation}\label{eq:two-scale_Laplace_law}
\alpha_\lliq\pth{p_\liq - p_\gas - \sigma H} + \alpha_\sliq \pth{p_\liq - p_\gas - \frac{2}{3}\sigma\frac{\Sigma_\sliq}{\alpha_\sliq}} = 0,
\end{equation}
\end{subequations}
which determines the volume fraction $\alpha_\lliq$ and closes the system.

\begin{figure}[h]
\centering
\begin{tikzpicture}
				\node[opacity=0.7] at (0,0) (Fig) {\includegraphics[width=.4\linewidth]{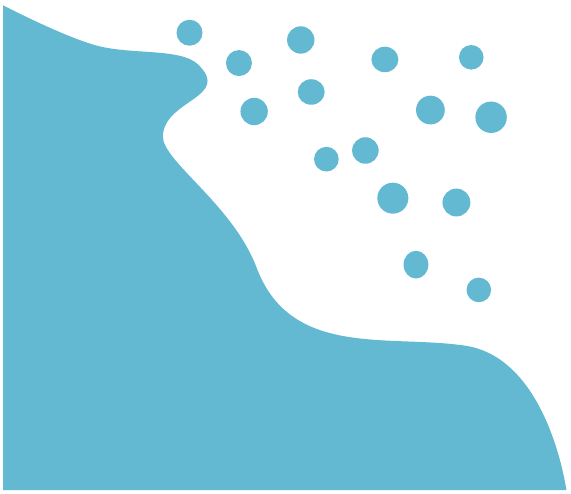}};
				\node[text width=3cm, font=\bfseries, blue] at (0.6,-1.3) (LSLW) {Large-scale Laplace Law};
				\node[circle, minimum size=6mm,draw=blue, very thick] at (.15,-.65) (LScircle) {};
				\coordinate (EllipseCenter) at (1.28,1.4);
				\coordinate (EllipseBorder) at (1.,1.);
				\begin{scope}[shift={(EllipseCenter)}, rotate=-30]
					\draw[draw=red, very thick] (0,0) ellipse (0.8cm and 0.4cm);
				\end{scope}
				\node[text width=3cm, font=\bfseries, red] at (1.6,0.4) (SSLW) {Small-scale Laplace Law};	
				\draw[draw=violet, very thick] (-0.5,1.5) ellipse (0.7cm and 0.4cm);
				\node[text width=3cm, font=\bfseries, violet] at (-1.2,0.8) (MXLW) {Two-scale Laplace Law};
\end{tikzpicture}
\centering
\caption{Sketch of the a two-phase flow configuration representing different regions corresponding to different regimes with indication of the corresponding Laplace laws: the separate-regime with the large-scale Laplace law (blue), the disperse regime with the small-scale Laplace law (red), the mixed regime with liquid droplets near the large-scale interface governed by the two-scale Laplace law (purple).}
\label{fig:two-scale_Laplace_sketch}
\end{figure}

Here, the following notations have been used. The effective pressure $\peff$ accounts for the thermodynamic pressures of both the liquid and the gas but also for the sub-scale surface tension effects associated with the droplets, its expression is given by
\begin{equation}
\peff = \alpha_\gas p_\gas + \alpha_\liq p_\liq - \frac{2}{3}\sigma\Sigma_\sliq.\label{eq:effective_pressure}
\end{equation}
The capillary tensor $\sigma\bm{\Omega}$ corresponds to the Continuum Surface Stress tensor \cite{lafaurie:1994,gueyffier:1999,perigaud:2005,schmidmayer:2017}, and accounts for surface tension between the gas and the liquid at the large-scale interface. It is defined as
\begin{equation}\label{eq:capillarity_tensor}
\sigma\bm{\Omega} = \sigma|\nabla\alpha_\lliq|\pth{\Id - \frac{\nabla\alpha_\lliq\otimes\nabla\alpha_\lliq}{|\nabla\alpha_\lliq|^2}}.
\end{equation}
Finally, eq. \eqref{eq:two-scale_Laplace_law} represents the two-scale Laplace equilibrium in which $H$ denotes the local curvature (sum of the principal curvatures) of the large-scale interface, i.e. large-scale curvature, and is given by
\begin{equation}
H = -\nabla\cdot\pth{\frac{\nabla\alpha_{\lliq}}{|\nabla\alpha_{\lliq}|}}.
\end{equation}
Moreover, for a population of spherical droplets with radius $r_{\sliq}$, we have the following relation between interfacial area density and volume fraction
\begin{equation}
r_\sliq = \frac{3\alpha_\sliq}{\Sigma_\sliq},\label{eq:mean_sauter_diameter}
\end{equation}
while for a polydisperse population, $r_\sliq$ defined by \eqref{eq:mean_sauter_diameter} corresponds to half the mean Sauter diameter, which is an equivalent droplet radius often used to characterize sprays \cite{lefebvre:2017}. Consequently, the two-scale Laplace equilibrium \eqref{eq:two-scale_Laplace_law} correctly accounts for surface tension at both scales and recovers the well-known Laplace pressure jumps in each regime as sketched in Fig. \ref{fig:two-scale_Laplace_sketch}. In the separate interface regime, i.e. when $\alpha_\sliq \to0$, the pressure jump is given by the local curvature of the interface $H$,
\begin{equation}
p_\liq - p_\gas =\sigma H,\label{eq:large_scale_laplace}
\end{equation}
and we recover the large-scale Laplace law. In the disperse regime, i.e. when $\alpha_\lliq\to0$, the pressure jump is determined by the equivalent radius following the small-scale Laplace law,
\begin{equation}
p_\liq - p_\gas = \frac{2\sigma}{r_\sliq}.\label{eq:small_scale_laplace}
\end{equation}
In particular, this result justifies our modelling choices concerning surface tension. Indeed, the interfacial area density equation \eqref{eq:IAD_model}, being used as a constraint in the variational principle, plays a key role in the resulting the small-scale Laplace law. Other interfacial area density equations may not result in the correct droplet Laplace law. For instance, the interfacial area density equation used in \cite{herard:2025} does not yield any contribution of the small scale in the Laplace law as it does not account for compressibility and corresponds to \eqref{eq:IAD_model} with a zero right-hand side. Similarly, for the large scale, eq. \eqref{eq:large_scale_laplace} justifies our choice for $\Pot_{\sigma}^{(\gas-\lliq)}$. In \cite{peshkov:2025}, an out-of-equilibrium model for surface tension has been proposed, with in particular $\Pot_{\sigma}^{(\gas-\lliq)}\propto\delta|\nabla\alpha_\lliq|^2$, where $\delta$ is a constant length scale. At equilibrium, the model results in a pressure jump proportional to $\delta\Delta\alpha_\lliq$, instead of the local curvature, $H=-\nabla\cdot\pth{\nabla\alpha_\lliq / |\nabla\alpha_\lliq|}$, as one would expect.
   
In the transition zone, the two Laplace laws, \eqref{eq:large_scale_laplace} and \eqref{eq:small_scale_laplace}, are combined in the two-scale Laplace law \eqref{eq:two-scale_Laplace_law}, since the gas is present as both scales and needs to accommodate both the large-scale interface and the local droplets. 

Owing to the variational framework used, model \eqref{syst:two_scale_equilibrium} admits a supplementary conservation law for the Hamiltonian associated with the Lagrangian \eqref{eq:two_scale_lagrangian}. The Hamiltonian $\Ham =\rho\Etot$, is given by the total energy $\Kin + \Pot$, and its conservation law reads
\begin{equation}
\partial_t\pth{\rho\Etot} + \nabla\cdot\pth{(\rho\Etot + \peff) \vel -\sigma\bm{\Omega}\vel -\sigma\tfrac{\nabla\alpha_\lliq}{|\nabla\alpha_\lliq|}\Dt\alpha_\lliq } = 0.\label{eq:total_energy_conservation}
\end{equation} 
We recall that in the isothermal context, $\Etot$ corresponds to the total \textit{free} energy, but for convenience, we simply refer to it as total energy. In this work, it plays the role of mathematical entropy, consequently, in what follows, we may refer to it as energy or entropy indifferently.

The second stage of the derivation strategy is to derive an out-of-equilibrium version of model \eqref{syst:two_scale_equilibrium}, that is equipped with dissipative source terms that drive the system back to equilibrium. First, to get the out-of-equilibrium model, we consider again the Lagrangian \eqref{eq:two_scale_lagrangian}. Instead of considering independent variations for the volume fraction, i.e. $\alpha_\lliq\in\Xiset$, we now assume a volume fraction transport and set $\alpha_\lliq\in\Bset$. Applying the Stationary Action Principle \eqref{eq:stationary_action}, then yields the out-of-equilibrium model which is identical to \eqref{syst:two_scale_equilibrium}, but with the pressure Laplace equilibrium \eqref{eq:two-scale_Laplace_law} that is replaced with the transport equation
\begin{equation}
\Dt\alpha_\lliq = 0. \label{eq:transport_alpha_hors_eq}
\end{equation}
It is for this system that we will ultimately derive the necessary source terms in order to obtain the two-scale model with inter-scale mass transfer. Consequently, it seems appropriate to provide some comments on its mathematical structure at this stage. The resulting out-of-equilibrium model involves gradients in its fluxes, however, setting $\w=\nabla\alpha_\lliq$ as independent variable and adjoining its evolution equation, 
\begin{equation}\label{eq:w_grad_alpha}
\Dt\w + \pth{\nabla\vel}\w = \bm{0},
\end{equation}
to the system, we obtain an augmented first-order system. This augmented system is general weakly hyperbolic as specified by the following proposition.

\begin{proposition}[Weak hyperbolicity]
The out-of-equilibrium model formed by eqs. \eqref{syst:two_scale_equilibrium_z_eq} to \eqref{syst:two_scale_equilibrium_vel_eq} and eq. \eqref{eq:transport_alpha_hors_eq}, recast into a first-order system by setting $\mathbf{w}=\nabla\alpha_\lliq$ and adjoining eq. \eqref{eq:w_grad_alpha}, is weakly hyperbolic. For any direction $\bm{\omega}\in\mathbb{S}^2$, its eigenvalues are real and are given by 
\begin{subequations}\label{eq:augmented_syst_eigenvalues}
\begin{align}
\lambda_{\mathrm{conv}} & = u_{\bm{\omega}},\\
\lambda_{\mathrm{ac}}^{\pm} & = u_{\bm{\omega}} \pm \frac{c_{\mathrm{f,eff}}}{\sqrt{2}}\sqrt{1+\Adimsurf\sin^2(\theta) + \sqrt{\pth{1-\Adimsurf\sin^2(\theta)}^2 + 4\Adimsurf \cos^2(\theta)\sin^2(\theta)}},\\
\lambda_{\mathrm{cap}}^{\pm} & = u_{\bm{\omega}} \pm \frac{c_{\mathrm{f,eff}}}{\sqrt{2}}\sqrt{1+\Adimsurf\sin^2(\theta) -\sqrt{\pth{1-\Adimsurf\sin^2(\theta)}^2 + 4\Adimsurf \cos^2(\theta)\sin^2(\theta)}}.
\end{align}
\end{subequations}
Here, $u_{\bm{\omega}}=\vel\cdot\bm{\omega}$ denotes the velocity in the $\bm{\omega}$-direction, $\theta$ the angle between $\bm{\omega}$ and the large-scale interface normal $\mathbf{w}/|\mathbf{w}|$, i.e. $\cos(\theta)=\bm{\omega}\cdot\mathbf{w}/|\mathbf{w}|$, while $\Adimsurf= \sigma|\w|/(\rho c_{\mathrm{f,eff}}^2)$ and $c_{\mathrm{f,eff}}$ is defined by
\begin{equation}
c_{\mathrm{f,eff}}^2 = Y_\gas c_\gas^2 + Y_\liq c_{\liq,\mathrm{eff}}^2, \label{eq:effective_frozen_sound_velocity}
\end{equation} 
with $c_{\liq,\text{eff}}^2:=c_{\liq}^2 - \tfrac{2}{9}\sigma\Sigma_\sliq/(\alpha_\liq \rho_\liq)$. Here, $c_\liq$ and $c_\gas$ respectively denote the isothermal speed of sound of the liquid and the gas, which are defined via $c^2_\flat = p_\flat'(\rho_\flat)$ with $\flat=\liq,\gas$.

The acoustic eigenvalues $\lambda_{\mathrm{ac}}^{\pm}$ are simple. For $\theta\notin\tfrac{\pi}{2}\mathbb{Z}$, the capillary eigenvalues $\lambda_{\mathrm{cap}}^{\pm}$ are also simple while the convective eigenvalue $\lambda_{\mathrm{conv}}$ has one missing eigenvector. When $\theta\in\pi\mathbb{Z}$, i.e. when $\bm{\omega}$ is normal to the interface, the capillary and the convective eigenvalues coincide and there are two missing eigenvectors. When $\theta \in\tfrac{\pi}{2}+\pi\mathbb{Z}$, i.e. when $\bm{\omega}$ is tangential to the interface, the system is hyperbolic as it admits a full basis of eigenvectors. Finally, for all directions, the convective eigenvalue is linearly degenerate for all its eigenvectors.
\end{proposition}
\begin{proof}
The proof of these results is reported in Appendix \ref{app:hyperbolicity}.
\end{proof}

Here, the mixture sound speed $c_{\text{f,eff}}$ corresponds to the so-called \textit{frozen} mixture sound speed. The \textit{frozen} sound speed is often encountered single-velocity, two-pressure two-fluid models \cite{saurel:2009}. Here, its definition relies on the modified liquid speed of sound $c_{\liq,\text{eff}}$ that accounts for the effect of small-scale surface tension. The impact of the large-scale surface tension is represented by $\mathfrak{a}$ which represents a non-dimensional large-scale surface energy. Finally, note that weak hyperbolicity is a common feature of compressible multi-fluid models using the Continuum Surface Stress approach for surface tension \cite{schmidmayer:2017,chiocchetti:2021}. For dispersive systems, or more generally systems involving higher-order derivatives, the augmented form may be more amendable to mathematical analysis than the original form of the equations \cite{bresch:2015,bresch:2019a,giovangigli:2023,gouin:2019}. Augmented systems have also been derived specifically to provide hyperbolic approximations to dispersive systems \cite{dhaouadi:2019}.\\

We now aim to equip the out-of-equilibrium model with appropriate source terms. First, since the model involves the same physical energies as the model at equilibrium initially derived, the Hamiltonian is the same of both models and the total energy equation \eqref{eq:total_energy_conservation} remains valid. As the variational principle provides a compatible thermodynamic structure to the derived systems --- given by their common expression for the Hamiltonian which plays the role of mathematical entropy --- we may add a relaxation source term on the volume fraction equation in order to drive it towards its Laplace equilibrium \eqref{eq:two-scale_Laplace_law} and obtain a dissipative process. Doing so, we obtain the following system
\begin{subequations}
\begin{align}
\Dt\alpha_\lliq  & = R_{\alpha_\lliq},\\
\Dt z_\sliq  & = 0,\\
\partial_t m_\gas + \nabla\cdot\pth{m_\gas \vel}  & = 0,\\
\partial_t m_\lliq + \nabla\cdot\pth{m_\lliq \vel} & = 0,\\
\partial_t m_\sliq + \nabla\cdot\pth{m_\sliq \vel}  & = 0,\\
\partial_t\pth{\rho\vel} + \nabla\cdot\pth{\rho\vel\otimes\vel + \peff\Id -\sigma\bm{\Omega}} & = \bm{0},
\end{align}\label{syst:two_scale_dissipative}
with
\begin{equation}
R_{\alpha_\lliq} = \frac{1}{\varepsilon}\brck{\alpha_\lliq\pth{p_\liq - p_\gas - \sigma H} + \alpha_\sliq \pth{p_\liq - p_\gas - \frac{2}{3}\sigma\frac{\Sigma_\sliq}{\alpha_\sliq}}},\label{eq:dissipative_laplace_source_term}
\end{equation}
\end{subequations}
for which the total energy --- and mathematical entropy --- equation reads
\begin{multline}
\partial_t\pth{\rho\Etot} + \nabla\cdot\pth{(\rho\Etot + \peff) \vel -\sigma\bm{\Omega}\vel -\sigma\tfrac{\nabla\alpha_\lliq}{|\nabla\alpha_\lliq|}R_{\alpha_\lliq} } = \\ -\frac{1}{\alpha_\lliq\varepsilon}\brck{\alpha_\lliq\pth{p_\liq - p_\gas - \sigma H} + \alpha_\sliq \pth{p_\liq - p_\gas - \frac{2}{3}\sigma\frac{\Sigma_\sliq}{\alpha_\sliq}}}^2 \leq 0.\label{eq:dissipative_relax_total_energy}
\end{multline} 
For the proof of this result, we refer to Section \ref{sec:model} and to Appendix \ref{app:two-scale thermodynamics}.
Note that the source term $R_{\alpha_\lliq}$ appears both in the entropy production and entropy flux terms. This is because $R_{\alpha_\lliq}$ depends on gradients of the flow variables through $H$. Here, one may draw an analogy with Fourier heat flux: when added to the Euler equations, it induces both an entropy flux and entropy production in terms of temperature gradients.

The two-scale Laplace law \eqref{eq:two-scale_Laplace_law} encodes geometrical information of the flow. Reformulating it as dissipative process through the source term \eqref{eq:dissipative_laplace_source_term} will allow us to modify the aimed Laplace equilibrium in such a way that it induces scale-separation and allows us to derive inter-scale mass transfer terms. This is the third and final stage of the derivation process which we develop in the following section.

\section{Derivation of the two-scale model: scale-separation and inter-scale mass transfer}\label{sec:model}

\begin{figure}[h]
\centering
\begin{tikzpicture}
				\node[opacity=0.7] at (-3.5,0) (Fig_pre) {\includegraphics[width=.4\linewidth]{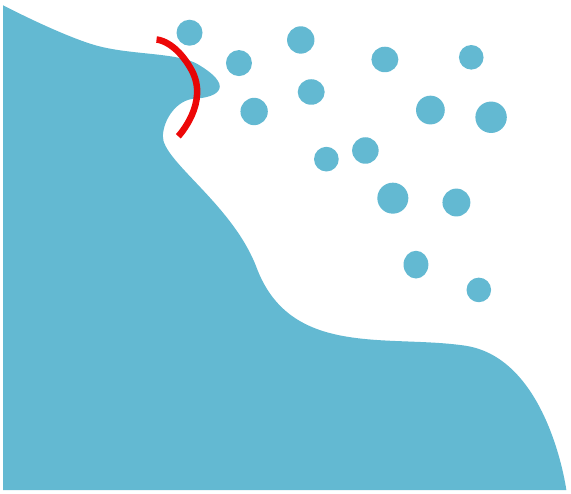}};
				\node[opacity=0.7] at (+3.5,0) (Fig_post) {\includegraphics[width=.4\linewidth]{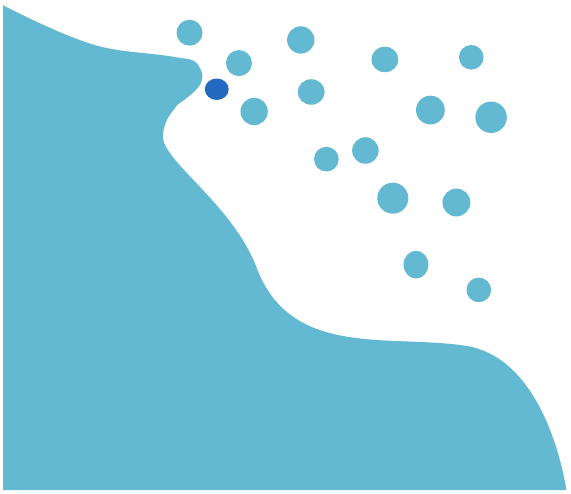}};
				\node[text width=2cm, font=\bfseries, red] at (-5,0.7) (H) {$H>H_{\text{max}}$};
				\node[text width=4.5cm, font=\bfseries, blue] at (3.2,0) (Atm) {$H\leq H_{\text{max}}$ \\ Inter-scale mass transfer \& interface regularization};
				\draw[gray,-{Triangle[length=5mm, width=4mm]},line width=2mm] (Fig_pre.east) -- (Fig_post.west);
\end{tikzpicture}
\centering
\caption{Sketch of the inter-scale mass transfer and interface regularization process induced by the limiting of the large-scale curvatures: when local curvature exceeds the threshold $\Hmax$, droplets are torn off from the large-scale interface.}
\label{fig:two-scale_Laplace_mass_transfer}
\end{figure}

The previously derived models \eqref{syst:two_scale_equilibrium} and \eqref{syst:two_scale_dissipative} allow for the co-existence of both scales, they do not yet contain any characteristic length separating the two. Consequently, at this stage, the large-scale interface may still develop arbitrarily small deformations and there is no mechanism to transfer information from one scale to the other. In this section, we propose a modification of the relaxation source term \eqref{eq:dissipative_laplace_source_term} and the derivation of accompanying inter-scale mass transfer source terms in order to introduce a scale separation process in the two-scale model. The proposed mechanism is sketched in Fig. \ref{fig:two-scale_Laplace_mass_transfer}. We introduce a curvature threshold $\Hmax$ and impose that large-scale interface curvatures may not exceed this threshold. As the flow deforms the interface, kinks develop locally on the interface. Should their curvature reach the threshold $\Hmax$, we trigger an atomization process: droplets detach from the large-scale interface and are transferred to the small scale thus removing the interface kinks and regularizing the large-scale interface.

We now proceed to the derivation of the model. As after modification of the volume fraction relaxation source term, its compatibility with the second principle of thermodynamics is lost, we derive the expression of the inter-scale mass transfer terms in order to recover the dissipative structure. We thus consider the system with the following source terms, which are yet to be determined,
\begin{subequations}\label{syst:two_scale_model}
\begin{align}
\Dt\alpha_\lliq  & = R_{\alpha_\lliq},\\
\Dt z_\sliq  & = R_{z_\sliq},\\
\partial_t m_\gas + \nabla\cdot\pth{m_\gas \vel}  & = 0,\\
\partial_t m_\lliq + \nabla\cdot\pth{m_\lliq \vel} & = R_{m_\lliq},\\
\partial_t m_\sliq + \nabla\cdot\pth{m_\sliq \vel}  & = R_{m_\sliq},\\
\partial_t \pth{\rho\vel} + \nabla\cdot\pth{\rho\vel\otimes\vel + \peff\Id -\sigma\bm{\Omega}} & = \bm{R}_{\rho\vel}.
\end{align}
\end{subequations}
As we are interested in the modelling of inter-scale mass transfer and consider no phase change, we do not consider any source term for the partial mass of the gaseous phase. First, the inter-scale mass transfer must conserve the total liquid mass, and we set
\begin{equation}
	R_{m_\sliq} = - R_{m_\lliq}.\label{eq:Rm_d_Rm_liq}
\end{equation}
Next, with these source terms, the entropy equation becomes
\begin{multline}
\partial_t\pth{\rho\Etot} + \nabla\cdot\pth{(\rho\Etot + \peff)\vel - \sigma\bm{\Omega}\vel - \sigma\tfrac{\nabla\alpha_\lliq}{|\nabla\alpha_\lliq|}R_{\alpha_\lliq}} = \\
\alpha_\liq\pth{p_\liq - p_\gas - \frac{2}{3}\sigma\frac{\Sigma_\sliq}{\alpha_\liq}}\frac{R_{m_\lliq}}{m_\lliq} + \sigma\Sigma_\sliq \frac{R_{z_\sliq}}{z_\sliq} +\vel\cdot\bm{R}_{\rho\vel} \\
-\brck{\alpha_\lliq\pth{p_\liq - p_\gas -\sigma H} + \alpha_\sliq\pth{p_\liq - p_\gas - \frac{2}{3}\sigma\frac{\Sigma_\sliq}{\alpha_\sliq}}}\frac{R_{\alpha_\lliq}}{\alpha_\lliq}.\label{eq:dissipative_total_energy_balance}
\end{multline}
The proof of this result is provided in Appendix \ref{app:two-scale thermodynamics}. In particular, it shows the dissipative nature of the relaxation towards the Laplace equilibrium that has been proposed in the previous section. Indeed with $R_{m_\lliq}=0$, $R_{z_\sliq}=0$, $\bm{R}_{\rho\vel}=\bm{0}$, and $R_{\alpha_\lliq}$ as given by \eqref{eq:dissipative_laplace_source_term}, we obtain \eqref{eq:dissipative_relax_total_energy}. We now consider a relaxation towards a modified two-scale Laplace law to impose the curvature threshold $\Hmax$. To do so, we set
\begin{equation}
R_{\alpha_\lliq} = \frac{1}{\varepsilon}\brck{\alpha_\lliq\pth{p_\liq - p_\gas - \sigma \Hlim} + \alpha_\sliq \pth{p_\liq - p_\gas - \frac{2}{3}\sigma\frac{\Sigma_\sliq}{\alpha_\sliq}}},\label{eq:relax_to_modified_Laplace_law}
\end{equation}
with
\begin{equation}\label{eq:def_Hlim_with_C}
\Hlim = \mathds{1}_{\mathcal{C}}\min(H, \Hmax) + \pth{1 - \mathds{1}_{\mathcal{C}}}H.
\end{equation} 
Here $\mathcal{C}$ represents the conditions which need to be satisfied for the inter-scale mass transfer to be possible and thus to allow for the Laplace law to be modified. These are determined later on. 

Following the strategy sketched on Fig. \ref{fig:two-scale_Laplace_mass_transfer}, we derive the necessary inter-scale mass transfer source terms which allows us to recover the dissipative structure. As the generation of droplets produces interfacial area density, we first relate $R_{z_\sliq}$ to $R_{m_\sliq}$. Recalling the definition $z_\sliq=\rho_\liq^{2/3} \Sigma_\sliq / \rho$, we have that
\begin{equation}
\frac{\mathrm{d}z_\sliq}{z_\sliq} = \frac{2}{3}\frac{\mathrm{d}\rho_{\liq}}{\rho_{\liq}} + \dfrac{\mathrm{d}\Sigma_\sliq}{\Sigma_\sliq} - \dfrac{\mathrm{d}\rho}{\rho}.
\end{equation}
Here, the assumption of continuity of liquid thermodynamic properties across scales comes into play again. Indeed, since $\rho_\sliq=\rho_\lliq=:\rho_\liq$, the transfer of liquid mass between scales does not alter the local average density of the droplets. Consequently, we may assume that $\mathrm{d}\rho_\liq=0$ during the atomization process. Moreover, we have $\mathrm{d}\rho=0$ owing to total mass conservation. It then results that 
\begin{equation}
\frac{R_{z_\sliq}}{z_\sliq} = \frac{R_{\Sigma_\sliq}}{\Sigma_{\sliq}}.
\end{equation} 
Next, the droplets which are generated may have different sizes than those already present. Furthermore, for a given amount of liquid torn off from the large-scale interface, either a few large droplets or a lot of smaller droplets may be generated. This will necessarily impact the surface energy balance and it is thus necessary to introduce $\Savg$ and $\Vavg$, the average surface and volume of the generated droplets. Denoting $\dot{n}$ the rate of droplets generated, such that 
\begin{subequations}
\begin{align}
R_{\Sigma_\sliq} &= \Savg \dot{n},\\
R_{m_\sliq} &= \rho_\liq\Vavg \dot{n},
\end{align}
\end{subequations}
we then have
\begin{equation}
\frac{R_{z_\sliq}}{z_\sliq} = -\frac{\Savg}{\rho_\liq\Vavg}\frac{R_{m_\lliq}}{\Sigma_\sliq}.\label{eq:R_z_closure}
\end{equation}
Note that in the present setting, the spray is characterised only by its local volume fraction $\alpha_\sliq$ and interfacial area density $\Sigma_\sliq$, which allows the determination of the average droplet radius only. This corresponds to a reduced-order model for the spray which may be enriched in order to account for polydispersity \cite{laurent:2004} or droplet dynamics \cite{loison:2025}.

We now determine $R_{m_\lliq}$. To do so, we manipulate the entropy source term. Denoting $\zeta$ as the right-hand side of the entropy balance equation \eqref{eq:dissipative_total_energy_balance}, the entropy source term reads
\begin{multline}
\zeta = \alpha_\liq\pth{p_\liq - p_\gas - \frac{2}{3}\sigma\frac{\Sigma_\sliq}{\alpha_\liq}}\frac{R_{m_\lliq}}{m_\lliq} + \sigma\Sigma_\sliq \frac{R_{z_\sliq}}{z_\sliq} +\vel\cdot\bm{R}_{\rho\vel} \\
-\brck{\alpha_\lliq\pth{p_\liq - p_\gas -\sigma H} + \alpha_\sliq\pth{p_\liq - p_\gas - \frac{2}{3}\sigma\frac{\Sigma_\sliq}{\alpha_\sliq}}}\frac{R_{\alpha_\lliq}}{\alpha_\lliq}.
\end{multline} 
We set $\Delta H:= H - \Hlim$, such that $\Delta H\geq0$ when the local curvature exceeds the prescribed threshold $\Hmax$, and $\Delta H=0$ otherwise. Consequently, using \eqref{eq:relax_to_modified_Laplace_law}, we get
\begin{multline}
\zeta = \alpha_\liq\pth{p_\liq - p_\gas - \frac{2}{3}\sigma\frac{\Sigma_\sliq}{\alpha_\liq}}\frac{R_{m_\lliq}}{m_\lliq} + \sigma\Sigma_\sliq \frac{R_{z_\sliq}}{z_\sliq} +\vel\cdot\bm{R}_{\rho\vel} + \sigma\Delta H R_{\alpha_\lliq}\\
-\frac{1}{\alpha_{\lliq}\varepsilon}\brck{\alpha_\lliq\pth{p_\liq - p_\gas -\sigma \Hlim} + \alpha_\sliq\pth{p_\liq - p_\gas - \frac{2}{3}\sigma\frac{\Sigma_\sliq}{\alpha_\sliq}}}^2.
\end{multline}
Rearranging some of the terms and using the fact that $\Hlim\Delta H = \Hmax\Delta H$, results in
\begin{multline}
\zeta = \alpha_\liq\pth{p_\liq - p_\gas - \frac{2}{3}\sigma\frac{\Sigma_\sliq}{\alpha_\liq}}\pth{\frac{R_{m_\lliq}}{m_\lliq} + \frac{\sigma\Delta H}{\varepsilon} } + \sigma\Sigma_\sliq \frac{R_{z_\sliq}}{z_\sliq} +\vel\cdot\bm{R}_{\rho\vel} - \frac{\alpha_\lliq}{\varepsilon}\sigma^2\Delta H \Hmax\\
-\frac{1}{\alpha_{\lliq}\varepsilon}\brck{\alpha_\lliq\pth{p_\liq - p_\gas -\sigma \Hlim} + \alpha_\sliq\pth{p_\liq - p_\gas - \frac{2}{3}\sigma\frac{\Sigma_\sliq}{\alpha_\sliq}}}^2.
\end{multline}
We then cancel-out the first term by setting
\begin{equation}
R_{m_\lliq} = - \frac{1}{\varepsilon}\sigma m_{\lliq}\Delta H,
\end{equation}
and owing to \eqref{eq:R_z_closure}, the remaining terms read
\begin{multline}
\zeta = \vel\cdot\bm{R}_{\rho\vel} + \frac{\alpha_{\lliq}}{\varepsilon}\sigma\Delta H\brck{\sigma\frac{\Savg}{\Vavg} - \sigma\Hmax}\\
-\frac{1}{\alpha_{\lliq}\varepsilon}\brck{\alpha_\lliq\pth{p_\liq - p_\gas -\sigma \Hlim} + \alpha_\sliq\pth{p_\liq - p_\gas - \frac{2}{3}\sigma\frac{\Sigma_\sliq}{\alpha_\sliq}}}^2.
\end{multline}
In this expression, the term
\begin{equation}
\sigma\frac{\Savg}{\Vavg} - \sigma\Hmax\label{eq:surface_energy_balance}
\end{equation}
corresponds to the surface energy balance of the atomization process. The left-hand term denotes the surface energy density of the newly formed droplets, while the right-hand term corresponds to the surface energy density associated with the liquid kink that is torn off. In order to ensure consistency between scales, the droplets that are created must have their radius smaller than the characteristic length-scale, i.e.  $3\Vavg / \Savg \leq 1/\Hmax$.
In particular, the term \eqref{eq:surface_energy_balance} is positive as the creation of droplets leads to a net increase in the total surface area which must be provided. Choosing small values for the ratio $\Vavg/\Savg$ corresponds to the scenario in which the torn off liquid is shredded into multiple smaller droplets and requires more energy. In order to provide this energy, in this work, we extract it from the kinetic energy and set
\begin{equation}
\bm{R}_{\rho\vel} = -\frac{\sigma\alpha_\lliq \Delta H}{\varepsilon}\frac{\vel}{|\vel|^2}\brck{\sigma\frac{\Savg}{\Vavg} - \sigma\Hmax},\label{eq:momentum_sink}
\end{equation}
thus fully closing the system and resulting in the following entropy balance equation
\begin{multline}
\partial_t\pth{\rho\Etot} + \nabla\cdot\pth{(\rho\Etot + \peff)\vel - \sigma\bm{\Omega}\vel - \sigma\tfrac{\nabla\alpha_\lliq}{|\nabla\alpha_\lliq|}R_{\alpha_\lliq}} = \\
-\frac{1}{\alpha_\lliq \varepsilon}\brck{\alpha_\lliq\pth{p_\liq - p_\gas -\sigma \Hlim} + \alpha_\sliq\pth{p_\liq - p_\gas - \frac{2}{3}\sigma\frac{\Sigma_\sliq}{\alpha_\sliq}}}^2 \leq0.\label{eq:entropy_two_scale_transfer}
\end{multline}
The expression of the source terms that constitute the relaxation towards the modified Laplace law and the inter-scale mass transfer process are now determined. It only remains to determine the condition $\mathcal{C}$ in \eqref{eq:def_Hlim_with_C} under which these mechanisms activate. We introduce three conditions and thus $\mathcal{C}=\mathcal{C}_1\cap \mathcal{C}_2 \cap \mathcal{C}_3$.

We first define condition $\mathcal{C}_{1}$ to ensure that the mass transfer takes place on the outer side of the large-scale interface and thus we set
\begin{subequations}\label{eq:conditions_C1_to_C3}
\begin{align}
	\mathcal{C}_{1} = \left\{\alpha_{\lliq,\mathrm{min}} < \alpha_{\lliq} < \alpha_{\lliq,\mathrm{max}}\right\}.
\end{align}
The upper bound $\alpha_{\lliq,\mathrm{max}}$ guarantees that a sufficient amount of gaseous phase is available to receive the small-scale droplets, while the lower bound $\alpha_{\lliq,\mathrm{min}}$ ensures that the transfer occurs in a neighbourhood of the interface.

Next, since the small-scale model is valid only in the disperse regime, we introduce $\mathcal{C}_{2}$ to prevents full atomization by deactivating the inter-scale mass transfer once the small-scale volume fraction reaches or exceeds a prescribed upper bound $\alpha_{\sliq,\mathrm{max}}$. As such, we set
\begin{align}
	\mathcal{C}_{2} = \left\{\alpha_{\sliq} < \alpha_{\sliq,\mathrm{max}}\right\}.
\end{align}
Finally, we introduce $\mathcal{C}_{3}$ in order to guarantees that the available kinetic energy is sufficient to sustain the atomization process by setting
\begin{align}
\mathcal{C}_{3} = \left\{\alpha_{\lliq}\sigma\pth{\frac{\Savg}{\Vavg} - \Hmax} \le \frac{1}{2}\rho|\vel|^{2}\right\}.
\end{align}
\end{subequations}
 In particular, it implies the bound
$$|\bm{R}_{\rho\vel}| = \frac{\sigma\alpha_{\lliq}\Delta H}{\varepsilon}\frac{1}{|\vel|} \sigma\pth{\frac{\Savg}{\Vavg} - \Hmax} \leq  \frac{\sigma\Delta H}{\varepsilon}\frac{\rho|\vel|}{2},$$
so that the momentum source term remains bounded and cannot diverge as $|\vel| \to 0$. Moreover, it guarantees that $|\vel| \neq 0$ whenever the inter-scale mass transfer occurs.\\

In summary, the derived two-scale model consists of equations \eqref{syst:two_scale_model} with closures \eqref{eq:Rm_d_Rm_liq}, \eqref{eq:relax_to_modified_Laplace_law}, \eqref{eq:R_z_closure}, and \eqref{eq:momentum_sink} for the source terms which are defined through  \eqref{eq:def_Hlim_with_C} and \eqref{eq:conditions_C1_to_C3}. The model admits a mathematical entropy equation for which the source terms yield a signed entropy production as given by \eqref{eq:entropy_two_scale_transfer} and is weakly hyperbolic. \\

As a final note concerning the model, one may notice that the source term \eqref{eq:momentum_sink} is not Galilean invariant and is incompatible with the global momentum conservation. Its expression is the consequence of simplifying assumptions that will eventually need to be lifted. Indeed, aiming at developing a novel two-scale modelling strategy, with focus on the inter-scale mass transfer process, in this work, we have not considered effects such as turbulence or velocity non-equilibrium. As such, we have made the single-velocity assumption. This has reduced the available energy reservoirs from which we can draw the energy needed for the droplet generation, to the kinetic energy only, thus resulting in expression \eqref{eq:momentum_sink}. 

Physically, the shredding of the liquid structures into droplets is expected to occur under the effect of shear or turbulent fluctuations. Such effects can be modelled by including energies associated with the relative velocity and turbulent fluctuations into the Lagrangian as in \cite{haegeman_RelVel:2025}. Alternatively, one can also derive a two-velocity model based on a two-trajectory Stationary Action Principle \cite{haegeman_AllTopology:2025} and then model shear as friction between the phases. Doing so should make it possible to replace source term \eqref{eq:momentum_sink} with more physically consistent source terms, thereby recovering global momentum conservation and Galilean invariance. Still, because surface energy is generally much smaller than kinetic energy, the impact of this simplification is expected to be limited, and the proposed atomization mechanism is sufficient for our two purposes of proposing a new mathematically consistent model well-structured and amenable for robust and converging numerical simulations, as well as introducing a novel modelling and numerical strategy  well-tailored for realistic applications.

\section{Impact of the two-scale approach: numerical discretization and simulation results}
\label{sec:numerics}

In this section, by relying strongly on the mathematical properties of the model obtained in the previous section, a robust numerical scheme is developed. Beyond the hyperbolic structure of the resulting convective part of the system of PDEs, the dissipative structure of the model is essential and allows to design a dual time stepping relaxation strategy (mimicking the original works \cite{chen:1994,bouchut:2004}, even if the mathematical rigor is still out of reach) based on the modified Laplace law.  It not only regularizes the interface but maintains a coherent description of interfaces in atomizing flow, as well as allows to envision the notion of mesh convergence, while preserving the description of the spray at small scale, thus allowing to  remove a real hurdle in the field and introducing a new simulation paradigm.

After the description of the numerical method, a two-dimensional test case is considered to investigate the behaviour of the proposed model. Particular emphasis is placed on the regularization of the large-scale interface by the inter-scale mass transfer process, which enables to maintain a coherent description of interfaces in atomizing flows. While the objective if to illustrate and assess the modeling and numerical strategies, the proposed
 test-case and reference simulations are representative of the difficulties of more complex realistic simulations and it paves the way for a novel framework in existing industrial codes.

\subsection{Numerical method}
\label{ssec:num_method}
We start with the description of the numerical scheme, which is based on the Finite Volume approach combined with the method of lines for the time integration.
Setting $\mathbf{q} = \pth{m_{\lliq}, m_{\gas}, m_{\sliq}, \rho\alpha_{\ell}, \rho z_{\sliq}, \rho\vel^{\top}}^{\top}$, the two-scale model reads
\begin{equation}
	\partial_{t}\mathbf{q} + \dive\pth{\mathbf{F}^{\mathrm{hyp}}(\mathbf{q}) + \mathbf{F}^{\mathrm{cap}}(\grad\alpha_{\lliq})} = \frac{1}{\varepsilon}\mathbf{r}(\mathbf{q}, H),
\end{equation}
with
\begin{equation}
	\mathbf{F}^{\mathrm{hyp}}(\mathbf{q}) = \mathbf{q} \otimes \vel +
	\begin{bmatrix}
		\mathbf{0}_{5 \times d} \\
		\peff\Id
	\end{bmatrix},
	\qquad
	\mathbf{F}^{\mathrm{cap}}(\grad\alpha_{\lliq}) =
	\begin{bmatrix}
		\mathbf{0}_{5 \times d} \\
		-\sigma\bm{\Omega}
	\end{bmatrix},
\end{equation}
and where $\mathbf{r}(\mathbf{q},H)$ is defined by
\begin{equation}
	\mathbf{r}(\mathbf{q},H) = \begin{bmatrix}
		-\sigma m_{\lliq}\Delta H \\
		0 \\
		\sigma m_{\lliq}\Delta H \\
		\rho\brck{\alpha_\lliq\pth{p_{\liq} - p_{\gas} - \sigma\Hlim} + \alpha_{\sliq}\pth{p_{\liq} - p_{\gas} - \frac{2}{3}\sigma\frac{\Sigma_{\sliq}}{\alpha_{\sliq}}}} \\
		\frac{\Savg}{\Vavg}\frac{\sigma \alpha_{\lliq}\Delta H}{\Sigma_{\sliq}}\rho z_{\sliq} \\
		-\sigma\alpha_\lliq \Delta H\frac{\vel}{|\vel|^2}\sigma\pth{\frac{\Savg}{\Vavg} - \Hmax}
	\end{bmatrix}.
\end{equation}

Time integration is carried out using an operator splitting strategy. The system is decomposed into three subsystems. The first subsystem is hyperbolic and corresponds to the integration of the fluxes $\mathbf{F}^{\mathrm{hyp}}$. The second subsystem integrates the large-scale capillary fluxes $\mathbf{F}^{\mathrm{cap}}$. The third subsystem corresponds to the integration of the relaxation and inter-scale mass transfer terms $\bm{r}$, moreover, as already mentioned, we consider the limit of instantaneous relaxation, i.e. $\varepsilon \to 0$.

To update the value $\mathbf{q}^{n}$ at time $t^{n}$ over a time step $\Delta t^{n}$, the following time scheme is considered,
\begin{subequations}
\begin{align}
	\mathbf{q}^{\mathrm{hyp},(1)} &= \mathbf{q}^{n} - \Delta t^{n}\mathbf{F}^{\mathrm{hyp}}(\mathbf{q}^{n}), \\
	\mathbf{q}^{\mathrm{cap},(1)} &= \mathbf{q}^{\mathrm{hyp},(1)} - \Delta t^{n}\mathbf{F}^{\mathrm{cap}}(\grad\alpha_{\ell}^{\mathrm{hyp},(1)}), \\
	\mathbf{q}^{(1)} &= \mathbf{L}^{\mathrm{relax}}(\mathbf{q}^{\mathrm{cap},(1)}, H^{\mathrm{cap},(1)}), \\
	\mathbf{q}^{\mathrm{hyp},(2)} &= \mathbf{q}^{(1)} - \Delta t^{n}\mathbf{F}^{\mathrm{hyp}}(\mathbf{q}^{(1)}), \\
	\mathbf{q}^{\mathrm{cap},(2)} &= \mathbf{q}^{\mathrm{hyp},(2)} - \Delta t^{n}\mathbf{F}^{\mathrm{cap}}(\grad\alpha_{\lliq}^{\mathrm{hyp},(2)}), \\
	\mathbf{q}^{(2)} &= \frac{1}{2}\pth{\mathbf{q}^{n} + \mathbf{q}^{\mathrm{cap},(2)}}, \\
	\mathbf{q}^{n+1} &= \mathbf{L}^{\mathrm{relax}}(\mathbf{q}^{(2)}, H^{(2)}),
\end{align}
\end{subequations}
with $\mathbf{L}^{\mathrm{relax}}$ denoting the instantaneous relaxation operator. The scheme is similar to the one used in \cite{loison:2024} and consists in a second-order relaxation scheme applied to $\mathbf{F}^{\mathrm{hyp}}(\mathbf{q}) + \mathbf{F}^{\mathrm{cap}}(\grad\alpha_{\lliq})$ with an intermediate relaxation step \cite{jin:1995}, combined with a Lie splitting between $\mathbf{F}^{\mathrm{hyp}}(\mathbf{q})$ and $\mathbf{F}^{\mathrm{cap}}(\grad\alpha_{\lliq})$.

In view of the weak hyperbolicity of the augmented system --- ensured by the real character of the eigenvalues given in \eqref{eq:augmented_syst_eigenvalues} --- the characteristic wave speeds $\lambda$ satisfy the following bound
$$|\lambda|  \le |\vel|_{\infty} + \ceff\sqrt{1 + \Adimsurf}.$$
Since in this contribution only Cartesian grids with $\Delta x = \Delta y$ are used, the time step is determined using the following CFL-type condition
\begin{equation}\label{eq:CFL_estimate}
	\Delta t = \frac{C_{\mathrm{CFL}}\,\Delta x}{|\vel|_{\infty} + \ceff\sqrt{1 + \Adimsurf}}.
\end{equation}

The spatial discretization is based on the Finite Volume method. As such, for the first two subsystems, numerical flux approximation $\widehat{\mathbf{F}^{\flat}}$ of the inter-cell fluxes $\mathbf{F}^{\flat}$ ($\flat=\text{hyp, cap}$) is provided next. 
The numerical scheme is implemented using the \texttt{samurai} library \cite{bellotti:2023}.

\subsubsection*{The hyperbolic subsystem}

The first subsystem integrating the hyperbolic fluxes $\mathbf{F}^{\mathrm{hyp}}$ has the same wave structure as the Euler system with additional transported quantities. As such, an HLLC approximate Riemann solver \cite{toro:2009} is used. It provides an approximation of the solution to the Riemann problem in the direction $\bm{n}_L$ between a left state $\mathbf{q}_{L}$ and a right state $\mathbf{q}_{R}$ in the form of four constant states $\mathbf{q}_{L}, \mathbf{q}_{L}^{\star}, \mathbf{q}_{R}^{\star}, \mathbf{q}_{R}$, separated by three waves $s_{L} \leq s_{M} \leq s_{R}$. Wave speed estimates for the outer waves must be provided and following \cite{davies:1988}, we set
\begin{subequations}\label{eq:sL_sR_HLLC}
\begin{align}
	s_{L} &= \min\pth{\vel_{L} \cdot \bm{n}_{L} - {\ceff}_L, \vel_{R} \cdot \bm{n}_{L} - {\ceff}_R}, \\
	s_{R} &= \max\pth{\vel_{L} \cdot \bm{n}_{L} + {\ceff}_L, \vel_{R} \cdot \bm{n}_{L} + {\ceff}_R},
\end{align}
\end{subequations}
with $\ceff$ as in \eqref{eq:effective_frozen_sound_velocity}. The intermediate speed is determined as \cite{toro:2009}
\begin{equation}\label{eq:s_star_HLLC}
	s_{M} = \frac{\peffR - \peffL + \rho_{L}\pth{\vel_{L} \cdot \bm{n}_{L}}\pth{s_{L} - \vel_{L} \cdot \bm{n}_{L}} - \rho_{R}\pth{\vel_{R} \cdot \bm{n}_{L}}\pth{s_{R} - \vel_{R} \cdot \bm{n}_{L}}}{\rho_{L}\pth{s_{L} - \vel_{L} \cdot \bm{n}_{L}} - \rho_{R}\pth{s_{R} - \vel_{R} \cdot \bm{n}_{L}}},
\end{equation}
with $\peff$ as in \eqref{eq:effective_pressure}. Hence, the HLLC flux reads as follows \cite{toro:2009}
\begin{equation}\label{eq:HLLC_flux}
	\widehat{\mathbf{F}^{\mathrm{hyp}}}\pth{\mathbf{q}_{L}, \mathbf{q}_{R}} =
	\begin{cases}
		\mathbf{F}^{\mathrm{hyp}}(\mathbf{q}_{L}) \qquad &\text{if } 0 \le s_{L}, \\
		\mathbf{F}^{\mathrm{hyp}}(\mathbf{q}_{L}) + s_{L}\pth{\mathbf{q}_{L}^{\star} - \mathbf{q}_{L}} \otimes \bm{n}_{L} \qquad &\text{if } s_{L} < 0 \le s_{M}, \\
		\mathbf{F}^{\mathrm{hyp}}(\mathbf{q}_{R}) + s_{R}\pth{\mathbf{q}_{R}^{\star} - \mathbf{q}_{R}} \otimes \bm{n}_{L} \qquad &\text{if } s_{M} < 0 \le s_{R}, \\
		\mathbf{F}^{\mathrm{hyp}}(\mathbf{q}_{R}) \qquad &\text{if } 0 > s_{R},
	\end{cases}
\end{equation}
where the middle states $\mathbf{q}_{L}^{\star}$ and $\mathbf{q}_{R}^{\star}$ are determined as
\begin{equation}\label{eq:q_star_HLLC}
	\mathbf{q}_{\sharp}^{\star} =
	\frac{s_{\sharp} - \vel_{\sharp} \cdot \bm{n}_{L}}{s_{\sharp} - s_{M}}
	\begin{bmatrix}
		m_{\lliq,\sharp} \\
		m_{\gas,\sharp} \\
		m_{\sliq,\sharp} \\
		(\rho\alpha_{\lliq})_{\sharp} \\
		(\rho z_{\sliq})_{\sharp} \\
		\rho_{\sharp}\pth{\vel_{\sharp} + \pth{s_{M} - \vel_{\sharp} \cdot \bm{n}_{L}}\bm{n}_{L}}
	\end{bmatrix}, \qquad \sharp = L,R.
\end{equation}
Second-order accuracy in space is achieved using classical MUSCL scheme \cite{toro:2009, vanleer:1979}: neighbouring cell averages are used to construct a linear profile within each cell to estimate the cell interface values on both sides. The slopes are computed with the MINMOD limiter on the variables $\alpha_{\lliq}, \frac{\alpha_{\sliq}}{\alpha_{\sliq} + \alpha_{\gas}}, p_{\liq}, p_{\gas}, \vel$, and $z_{\sliq}$. This choice guarantees that all volume fractions reconstructed at the cell interfaces are admissible.

\subsubsection*{The capillarity subsystem}

For the subsystem integrating the large-scale surface tension fluxes, a centered flux is employed for the discretization of $\mathbf{F}^{\mathrm{cap}}(\w)$, in particular we set
\begin{equation}
	\widehat{\mathbf{F}^{\mathrm{cap}}}(\nabla_{h}\alpha_{\lliq,L}, \nabla_{h}\alpha_{\lliq,R}) = \frac{1}{2}
	\pth{\mathbf{F}^{\mathrm{cap}}(\nabla_{h}\alpha_{\lliq,L}) + \mathbf{F}^{\mathrm{cap}}(\nabla_{h}\alpha_{\lliq,R})},
\end{equation}
with a $\nabla_{h}\alpha_{\lliq,\sharp}$ discrete approximation of the cell-centered gradient $\grad\alpha_{\lliq,\sharp}$ ($\sharp=L,R$). A similar strategy has also been adopted in \cite{schmidmayer:2017,loison:2024}. The discrete gradient is computed using a standard second-order centered finite difference approximation such that in the cell indexed $(i,j)$, we have
\begin{equation}\label{eq:grad_alphal_disc}
	(\partial_{x}\alpha_{\lliq})_{i,j} = \frac{(\alpha_{\lliq})_{i+1,j} - (\alpha_{\lliq})_{i-1,j}}{2\Delta x}, \quad (\partial_{y}\alpha_{\lliq})_{i,j} = \frac{(\alpha_{\lliq})_{i,j+1} - (\alpha_{\lliq})_{i,j-1}}{2\Delta y}.
\end{equation}
The resulting scheme has second-order accuracy in space. For computational robustness and to avoid divisions by near-zero values, the large-scale capillary tensor $\bm{\Omega}$ in the definition of $\mathbf{F}^{\mathrm{cap}}$ is replaced by
\begin{equation}
	\bm{\Omega} = |\grad\alpha_{\lliq}|\pth{\Id - \frac{\grad\alpha_{\lliq} \otimes \grad\alpha_{\lliq}}{\pth{|\grad\alpha_{\lliq}| + \epsilon}^{2}}}. %
\end{equation}
with $\epsilon = 10^{-10}$. This numerical scheme corresponds to a finite volume discretization of the augmented system together with a centered discretization of the volume fraction gradient. Augmented forms have been used for numerical discretizations of system with surface tension \cite{schmidmayer:2017,lallement:2018} and may provide practical advantages as the structure of the augmented system may allow for the design of numerical schemes with non-linear stability properties \cite{bresch:2015a,bresch:2020}.

\subsubsection*{The non-local relaxation subsystem}

The third subsystem deals with the non-local relaxation and inter-scale mass transfer terms. Integrating
\begin{equation}
	\partial_{t}\mathbf{q} = \frac{1}{\varepsilon}\mathbf{r}(\mathbf{q}, H),
\end{equation}
in the limit of instantaneous relaxation $\varepsilon \to 0$ amounts to reaching the equilibrium state which satisfies
\begin{subequations}
\begin{align}	
	&\alpha_{\lliq}\pth{p_{\liq} - p_{\gas} - \sigma\Hlim} + \alpha_{\sliq}\pth{p_{\liq} - p_{\gas} - \frac{2}{3}\sigma\frac{\Sigma_{\sliq}}{\alpha_{\sliq}}} = 0, \\
	& \Delta H = 0.
\end{align}	
\end{subequations}
Following \cite{loison:2024}, the numerical integration of this subsystem relies on an implicit/explicit time integration strategy with respect to the fictitious time\footnote{We refer to $\tau$ as a fictitious ``time'' even though it does not carry the dimension of time.} $\tau = t/\varepsilon$, for which the corresponding dynamical system reads
\begin{equation}\label{eq:relaxed_system}
\begin{cases}
	\partial_{\tau}m_{\lliq} = -\sigma m_{\lliq}\Delta H, \\[2mm]
	\partial_{\tau}m_{\sliq} = \sigma m_{\lliq}\Delta H, \\[1mm]
	\partial_{\tau}m_{\gas} = 0, \\[1mm]
	\partial_{\tau}\alpha_{\lliq} = \alpha_{\lliq}\pth{p_{\liq} - p_{\gas} - \sigma\Hlim} + \alpha_{\sliq}\pth{p_{\liq} - p_{\gas} - \frac{2}{3}\sigma\frac{\Sigma_{\sliq}}{\alpha_{\sliq}}}, \\[1mm]
	\partial_{\tau}z_{\sliq} = \frac{\Savg}{\Vavg}\frac{\sigma\alpha_{\lliq}\Delta H}{\Sigma_{\sliq}}z_{\sliq}, \\[1mm]
	\partial_{\tau}(\rho\vel) = -\frac{\sigma\alpha_{\lliq}\Delta H\vel}{|\vel|^{2}}\sigma\pth{\frac{\Savg}{\Vavg} - \Hmax}.
\end{cases}
\end{equation}
This strategy bears similarity with the dual-time stepping method proposed in \cite{jameson:1991}, where an artificial pseudo-time dynamics is introduced to iteratively drive the solution towards the stationary state associated with the original problem. All equations but that of the large-scale liquid volume fraction are treated explicitly, and using an upper index $k$ to denote the successive iterations of the fictitious time-stepping algorithm, we thus set
\begin{subequations}
\begin{align}
	m_{\lliq}^{k+1} &= m_{\lliq}^{k} - \Delta\tau^{k}\sigma m_{\lliq}^{k}(\Delta H)^{k}, \label{eq:dual_ml} \\[1mm]
	m_{\sliq}^{k+1} &= m_{\sliq}^k +  \Delta\tau^{k}\sigma m_{\lliq}^{k}(\Delta H)^{k}, \\
	m_{\gas}^{k+1} &= m_{\gas}^{k}, \\
	z_{\sliq}^{k+1} &= z_{\sliq}^{k} + \Delta\tau^{k}\frac{\Savg}{\Vavg}\frac{\sigma\alpha_{\lliq}^{k}(\Delta H)^{k}}{\Sigma_{\sliq}^{k}}z_{\sliq}^{k}, \\
	(\rho\vel)^{k+1} &= (\rho\vel)^{k} -  \Delta\tau^{k}\frac{\sigma\alpha_{\lliq}^{k}(\Delta H)^{k}\vel^{k}}{|\vel^{k}|^{2}}\sigma\pth{\frac{\Savg}{\Vavg} - \Hmax}, \label{eq:dual_vel}
\end{align}
\end{subequations}
with $\Delta\tau^{k}$ the fictitious time step at the $k^\text{th}$ iteration. Since $m_{\gas}$ remains constant during the relaxation process, the large-scale liquid volume fraction equation is of the form
\begin{equation}
	\partial_{\tau}\alpha_{\lliq} = \mathcal{F}(\alpha_{\lliq}, m_{\lliq}, m_{\sliq}, z_{\sliq}, \Hlim).
\end{equation}
During each time step $\Delta\tau^{k}$, we keep the curvature of the large-scale interface fixed, and update it between the iterations. We then use a first-order linearly implicit scheme for the volume fraction, where $\mathcal{F}^{k+1}$ is replaced by its first-order Taylor expansion around $\mathcal{F}^{k}$ and where its variations with respect to $\Hlim$ are neglected (as it is kept over each time step). Doing so, we obtain the following scheme for the update of the large-scale liquid volume fraction
\begin{multline}\label{eq:dual_alphal}
	\alpha_{\lliq}^{k+1} = \alpha_{\lliq}^{k} + \frac{\Delta\tau^{k}}{1 - \Delta\tau^{k}\pth{\pad{\mathcal{F}}{\alpha_{\lliq}}}^{k}}\bigg[\mathcal{F}^{k} - \Delta\tau^{k}\sigma m_{\lliq}^{k}(\Delta H)^{k}\pth{\pth{\pad{\mathcal{F}}{m_{\lliq}}}^{k} - \bigg(\pad{\mathcal{F}}{m_{\sliq}}}^{k}  \\
	-\pth{\pad{\mathcal{F}}{z_{\sliq}}}^{k}\frac{\Savg}{\Vavg}\frac{z_{\sliq}^{k}}{\Sigma_{\sliq}^{k}}\frac{1}{\rho_{\liq}^{k}}\bigg)\bigg].
\end{multline}
The curvature of the large-scale interface is updated after each iteration of the dual-time stepping approach. In between virtual time iterations, the curvature is computed as follows
\begin{equation}
	H_{i,j}^{k} = \frac{1}{2\Delta x} \pth{[n_{x}]_{i+1,j}^{k} - [n_{x}]_{i-1,j}}^{k} + \frac{1}{2\Delta y}\pth{[n_{y}]_{i,j+1}^{k} - [n_{y}]_{i,j-1}^{k}}, 
\end{equation}
with $\bm{n}_{i,j}^{k} = [\grad\alpha_{\lliq}]_{i,j}^{k}/|\grad\alpha_{\lliq}|_{i,j}^{k}$, and where we once again use the centered approximation of the volume fraction gradient in each cell \eqref{eq:grad_alphal_disc}. For computational reasons, we localize the relaxation process. In particular, the unit normal vector is computed only when $|\grad\alpha_{\lliq}|_{i,j} > \mathtt{tol}_{\grad\alpha}$. Indeed, as discussed in \cite{nadim:1996} (see also \cite{orlando:2023}), certain quantities, such as the outward unit normal vector and the mean curvature, are properly defined only at points belonging to the interface. In the present work, we set $\mathtt{tol}_{\grad\alpha} = 10^{-3}$. 

The stepping algorithm iterates until an equilibrium state is reached. Numerically this is enforced using an absolute tolerance $\mathtt{atol}$ and a relative tolerance $\mathtt{rtol}$, and by requiring that the two following conditions are met
\begin{equation}
	\begin{cases}
		|\mathcal{F}|^{k} < \mathtt{atol} + \mathtt{rtol}\min(\sigma |H_{\lim}^{k}|, p_{0})
		\quad \text{or} \quad
		|\alpha_{\ell}^{k+1} - \alpha_{\ell}^{k}| < \mathtt{atol}, \\
		\Delta H^{k} < \mathtt{rtol}\,\Hmax.
	\end{cases}
\end{equation}
Here $p_{0}$ is a reference pressure that may be provided to the algorithm. The absolute and relative tolerances are set to $\mathtt{atol} = 10^{-12}$ and $\mathtt{rtol} = 10^{-10}$. Since the relaxation is non-local, if one cell does not satisfy the convergence criterion, the algorithm continues for all cells, which is why we have not indicated any indexes $(i, j)$ in the convergence criterion. Finally, if the number of iterations exceed $N=30$, the curvature is kept fixed and the algorithm relaxes towards the corresponding two-scale Laplace law. This avoids any numerical convergence issue related to troublesome cells which lie just outside of the interface but for which a curvature still needs to be computed. In most cases, the algorithm converges before reaching this stage.

When inter-scale mass transfer does not occur --- i.e. when the local curvatures do not exceed the threshold $\Hmax$ --- we only solve \eqref{eq:two-scale_Laplace_law}, since $\Delta H = 0$. This reduces to a single (non-local) equation for the volume fraction field. Consequently, the equilibrium state does not depend on the initial volume fractions and can be computed directly. In this case, the proposed scheme corresponds to a standard dual-time stepping approach \cite{jameson:1991} to compute this equilibrium. In the limit $\Delta\tau \to \infty$, the scheme reduces to a modified Newton--Raphson method which neglects the variations of the curvatures with respect to the volume fractions in the Jacobian matrix. As such, the virtual time step restrictions also allows us to avoid too large steps in the corresponding Newton--Raphson method. 
\subsection{Test case description}
\label{ssec:test_case}

We now propose to illustrate the inter-scale transfer mechanism that models atomization, along with its regularization properties. In the spirit of \cite{loison:2024}, we consider a two-dimensional test case in which a liquid column is deformed by an incident gaseous flow, leading to the formation of filaments on both sides of the distorted column. This configuration provides a curved interface that deforms down to the smallest scales and ultimately breaks up. Since this numerical experiment serves only as a proof of concept, the model parameters are deliberately chosen so that the time scale of column deformation is comparable to that of advection across the domain. Accordingly, only the mass-density ratio and capillarity coefficient representative of a standard water-air configuration are retained, whereas the sound speeds are reduced to limit the computational cost associated with the rapid propagation of shock waves. Nevertheless, this test case contains all the essential features needed to illustrate atomizing inter-scale mass transfer and its curvature-limiting and regularizing properties.

We consider a two-dimensional computational domain $\Omega = \SI[parse-numbers=false]{\pth{0,4} \times \pth{0,2}}{\meter\squared}$, filled with a liquid column of circular cross-section with radius $R = \SI{0.15}{\meter}$, centered at $\mathcal{C} = \SI[parse-numbers=false]{(1, 1)}{\meter}$, and immersed in a gaseous phase of air. The fluids obey a linearized barotropic equation of state
\begin{equation}
	p_\flat(\rho_\flat) = p_{0} + c_{0,\flat}^{2}\pth{\rho_{\flat} - \rho_{0,\flat}}, \qquad \flat=\liq,\gas.
\end{equation}
The reference pressure is set to $p_{0} = \SI[parse-numbers=false]{10^{5}}{\pascal}$ for both phases. For the liquid phase, we consider $c_{0,\liq} = \SI{10}{\meter\per\second}$, and $\rho_{0,\liq} = \SI[parse-numbers=false]{10^{3}}{\kilogram\per\meter\cubed}$, whereas for the gaseous phase we have $c_{0,\gas} = \SI{10}{\meter\per\second}$, and $\rho_{0,\gas} = \SI{1}{\kilogram\per\meter\cubed}$. The surface tension coefficient is set to $\sigma = \SI[parse-numbers=false]{10^{-2}}{\newton\per\meter}$. The final time is $T_{f} = \SI{2.5}{\second}$. An inlet boundary condition is imposed on the left side of the domain, with Dirichlet conditions on $\alpha_{\lliq}$, $\vel$, $\alpha_{\sliq}$, and $z_\sliq$, while homogeneous Neumann conditions are applied to the phasic pressures. An outlet boundary condition is imposed on the right side with homogeneous Neumann conditions for all components. The top and bottom boundaries are periodic.
Finally, the initial condition for the volume fraction is
\begin{equation}
	\alpha_{\lliq}(r) = \min\pth{\max(\alpha_{\mathrm{res}}, w(r)), \; 1 - \alpha_{\text{res}}},	
\end{equation}
where $r$ is the distance from the center of the liquid column, $\alpha_{\mathrm{res}}$ is a residual volume fraction, and $w$ is a smooth function defined as
\begin{equation}
	w(r) =
	\begin{cases} 
		\displaystyle \exp\pth{2\pth{\frac{r - R}{\varepsilon_{R}}}^{2}\frac{\pth{\frac{r - R}{\varepsilon_{R}}}^{2} - 3}{\pth{\pth{\frac{r - R}{\varepsilon_{R}}}^{2} - 1}^{2}}}, & R \le r < R + \varepsilon_{R}, \\[2mm]
		1, & r < R, \\
		0, & r \ge R + \varepsilon_{R},
	\end{cases}
\end{equation}
with $\varepsilon_{R}$ denoting the initial thickness of the interface. We consider $\alpha_{\mathrm{res}} = 10^{-8}$ and $\varepsilon_{R} = \frac{1}{5}R$. Moreover, for the initial condition, we set $p_{\gas} = p_{0,\gas}$ and
\begin{equation}
	p_{\liq}(r) =
	\begin{cases}
		p_{0,\liq}, & r \ge R + \varepsilon_{R}, \\[1mm]
		p_{0,\gas} + 
		\begin{cases}
			\sigma H, & R \le r < R + \varepsilon_{R} \text{ and } |\nabla\alpha_\lliq|>\texttt{tol}_{\nabla\alpha}, \\[1mm]
			\sigma/R, & \text{otherwise},
		\end{cases} & r < R + \varepsilon_{R}.
	\end{cases}
\end{equation}
For the velocity we have $u_{x} = Y_{\lliq}U_{0} + Y_{\gas}U_{1}$ with $U_{1} = \SI{6.66}{\meter\per\second}$ and $U_{0} = \SI{0}{\meter\per\second}$, whereas $u_{y} =  \SI{0}{\meter\per\second}$. All the small-scale variables are initialized to $0$. Finally, for the conditions \eqref{eq:conditions_C1_to_C3} introduced in the modelling section, we set $\alpha_{\lliq,\mathrm{min}} = 0.01, \alpha_{\lliq,\mathrm{min}} = 0.1$ to identify the outer layer of the large-scale interface, and $\alpha_{\sliq,\mathrm{max}} = 0.5$ to ensure the validity of the sub-scale model. 
\subsection{Numerical results and benefits of the two-scale approach}
\label{ssec:num_res}

We first present the numerical results obtained on a Cartesian grid consisting of $512 \times 256$ cells. The results are obtained with $C_{\mathrm{CFL}} = 0.4$ in \eqref{eq:CFL_estimate}. Finally, regarding the parameters related to the inter-scale mass transfer, we start by considering $\Hmax = \SI{40}{\per\meter}$ and set the ratio $\Savg/\Vavg$ such that $\kappa := 3\Hmax \Vavg/\Savg = 1$.

\begin{figure}[h!]
	\begin{subfigure}{0.5\textwidth}
		\centering
		\includegraphics[trim={0 0 0 4cm},clip,width=0.975\textwidth]{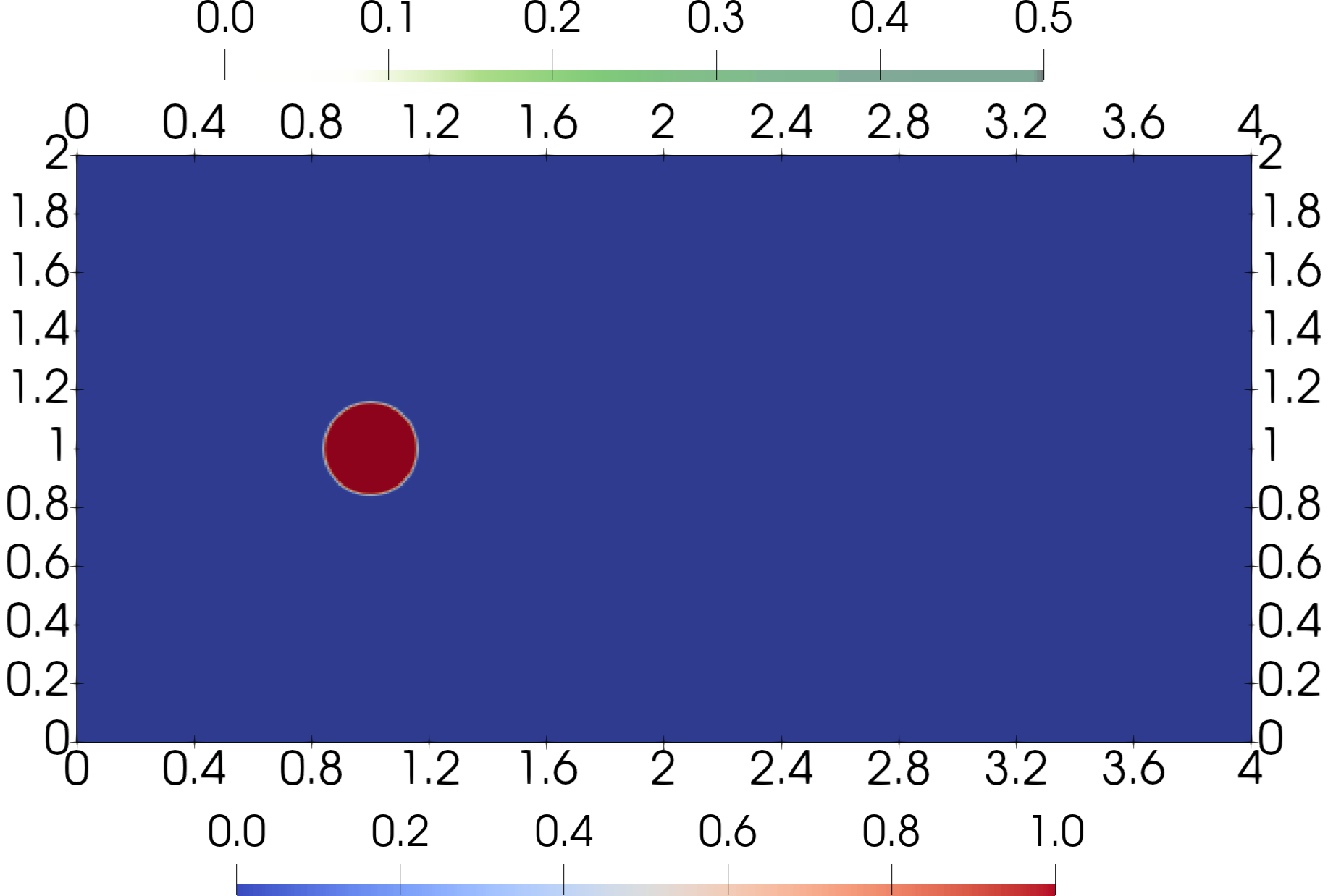}
	\end{subfigure}
	\begin{subfigure}{0.5\textwidth}
		\centering
		\includegraphics[trim={0 0 0 4cm},clip,width=0.975\textwidth]{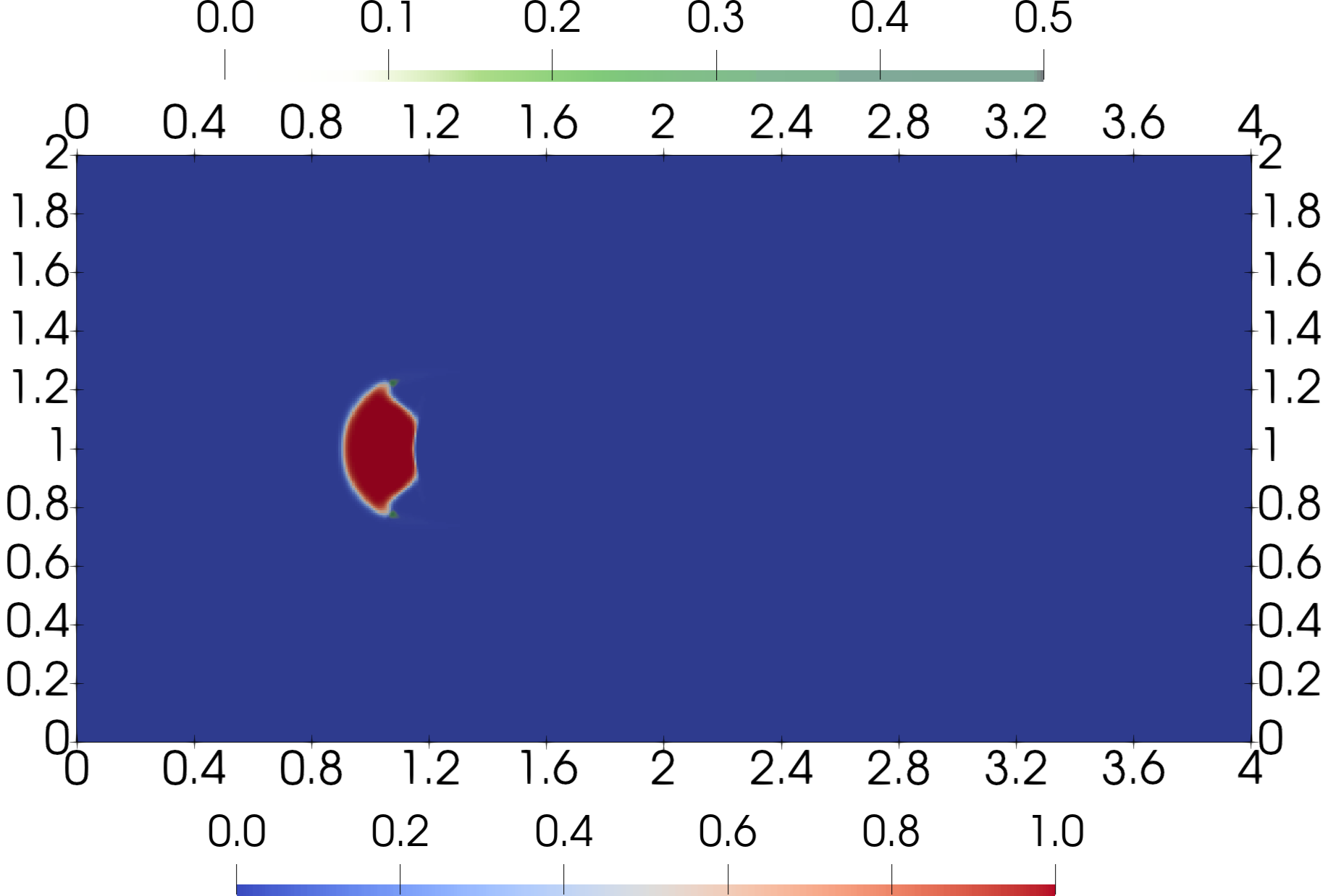}
	\end{subfigure}
	\begin{subfigure}{0.5\textwidth}
		\centering
		\includegraphics[trim={0 4cm 0 0},clip,width=0.975\textwidth]{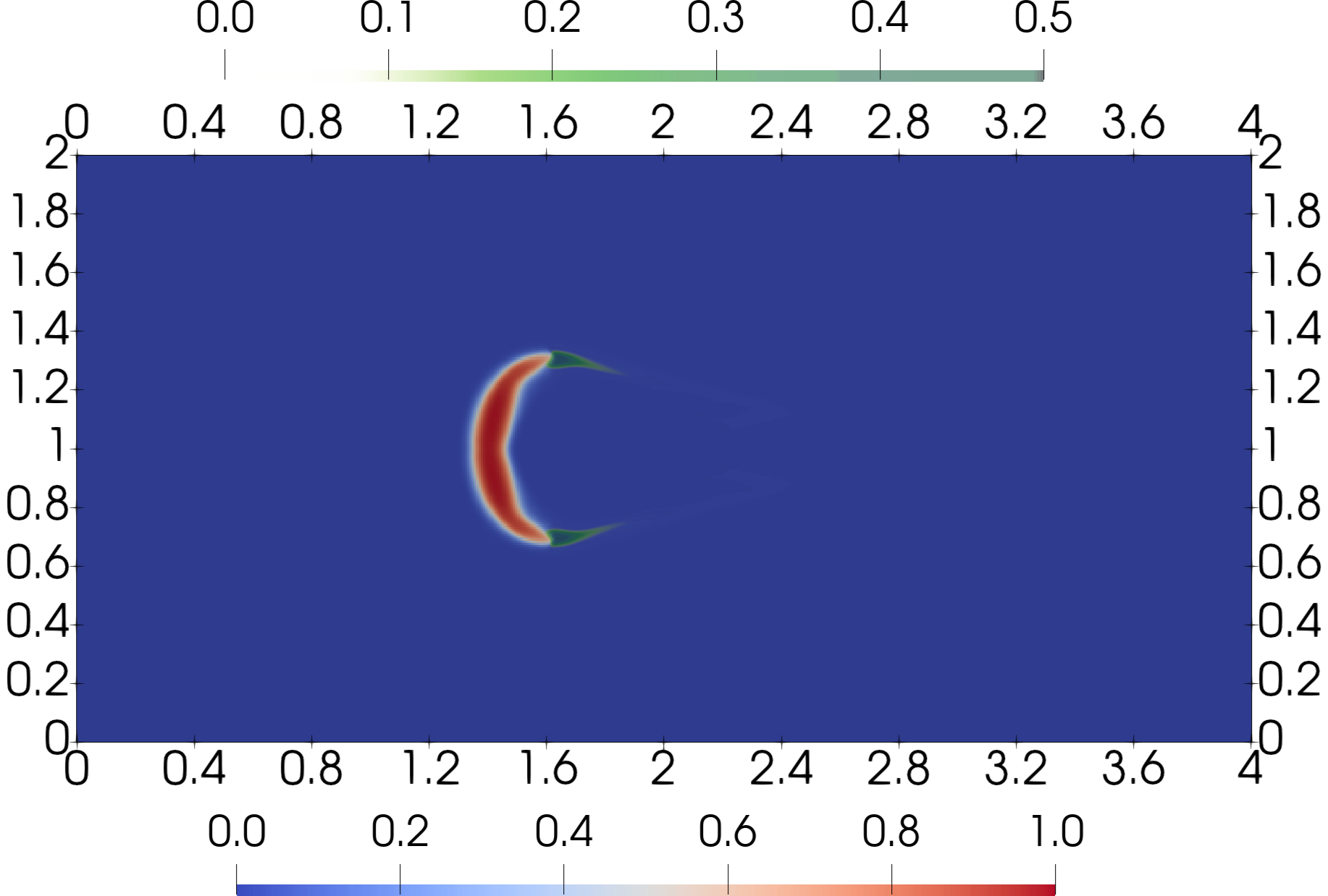}
	\end{subfigure}
	\begin{subfigure}{0.5\textwidth}
		\centering
		\includegraphics[trim={0 4cm 0 0},clip,width=0.975\textwidth]{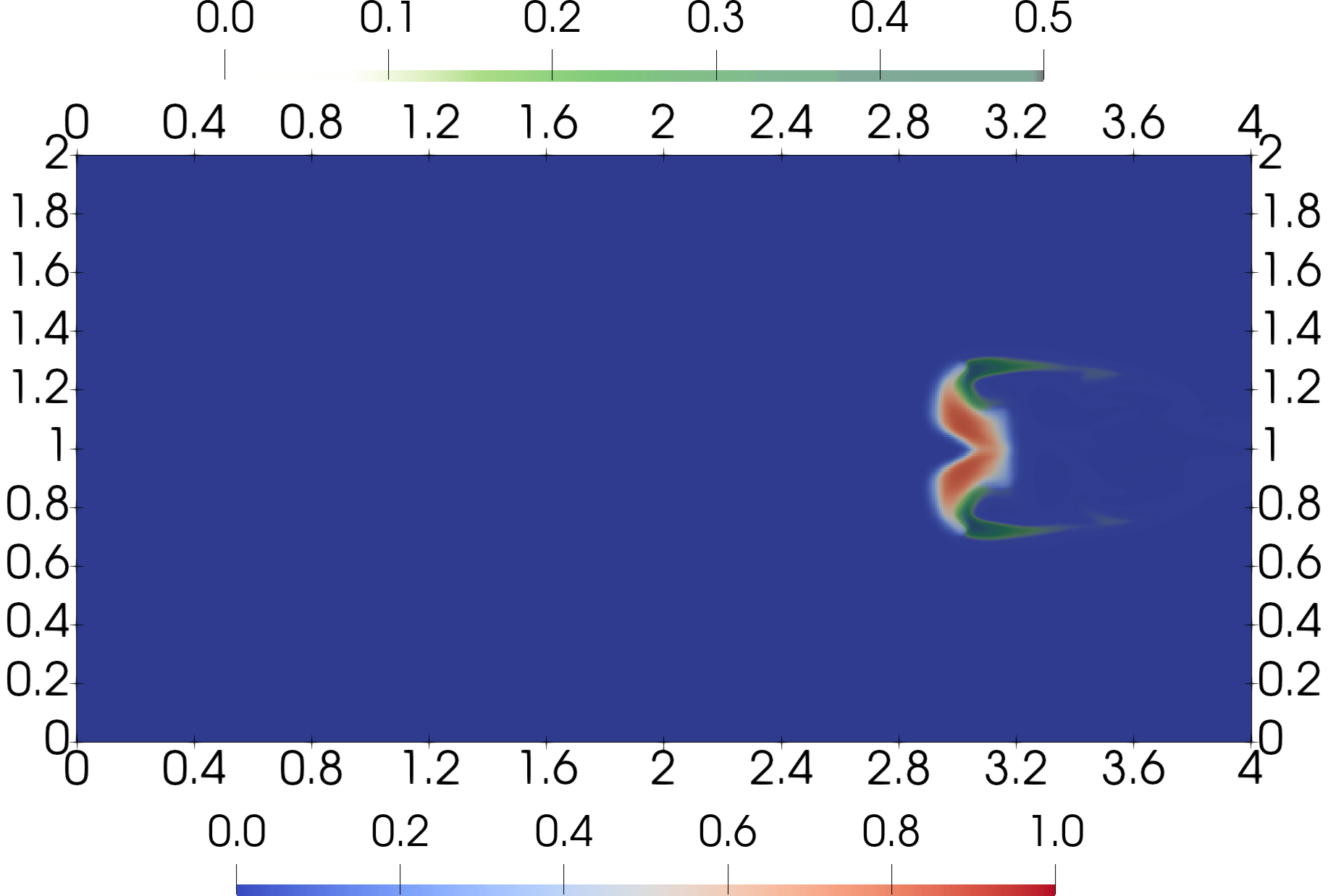}
	\end{subfigure}
	\caption{Evolution of interface dynamics. Top-left: $t = \SI{0}{\second}$. Top-right: $t = \SI{0.5}{\second}$. Bottom-left: $t = \SI{1.25}{\second}$. Bottom-right: $t = \SI{2}{\second}$. The colormap represents the large-scale volume fraction $\alpha_{\lliq}$, whereas the green contours show the small-scale volume fraction $\alpha_{\sliq}$.}
	\label{fig:evolution_column}
\end{figure}

\begin{figure}[h!]
	\begin{subfigure}{0.5\textwidth}
		\centering
		\includegraphics[width=0.975\textwidth]{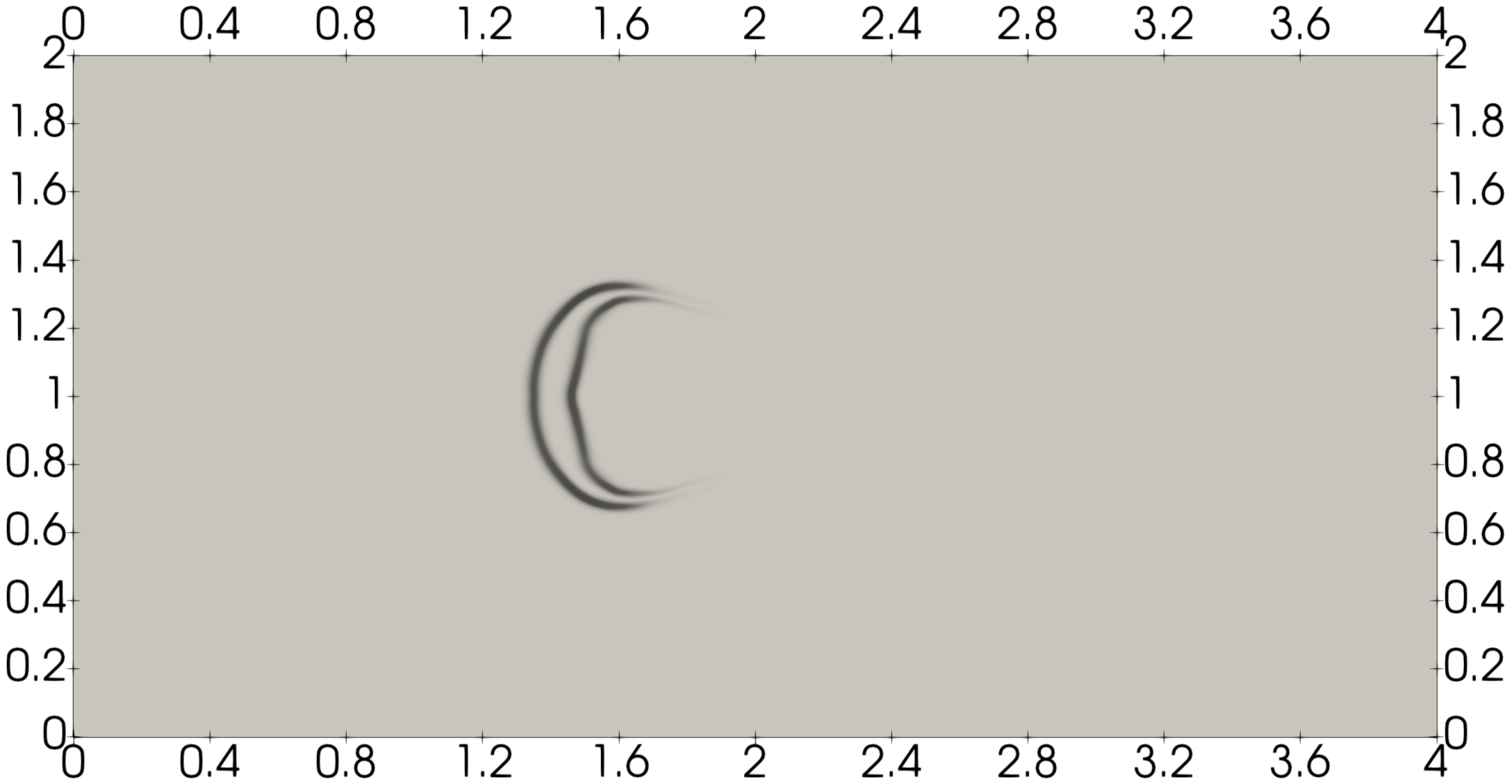}
	\end{subfigure}
	\begin{subfigure}{0.5\textwidth}
		\centering
		\includegraphics[width=0.975\textwidth]{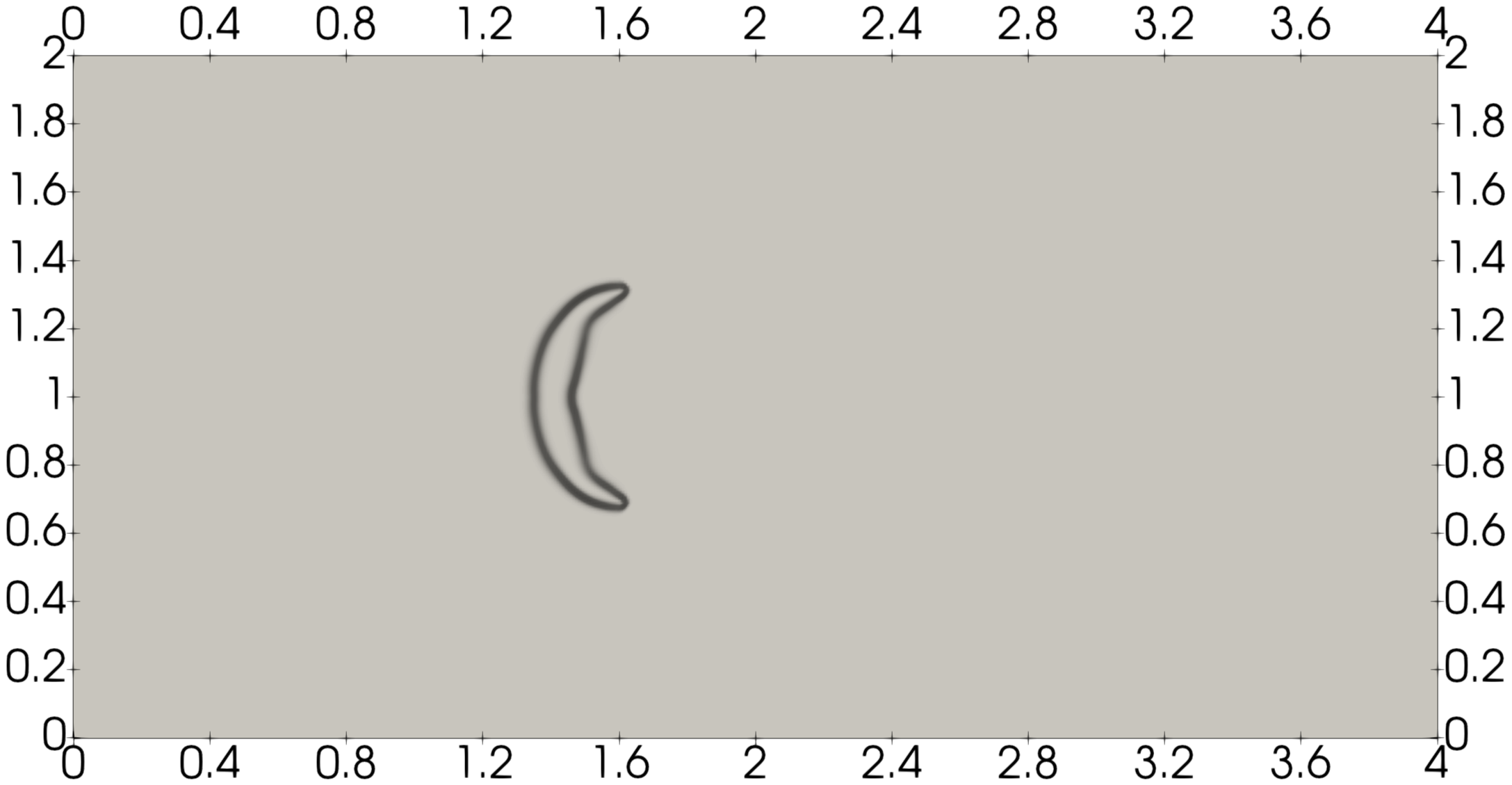}
	\end{subfigure}
	\begin{subfigure}{0.5\textwidth}
		\centering
		\includegraphics[width=0.975\textwidth]{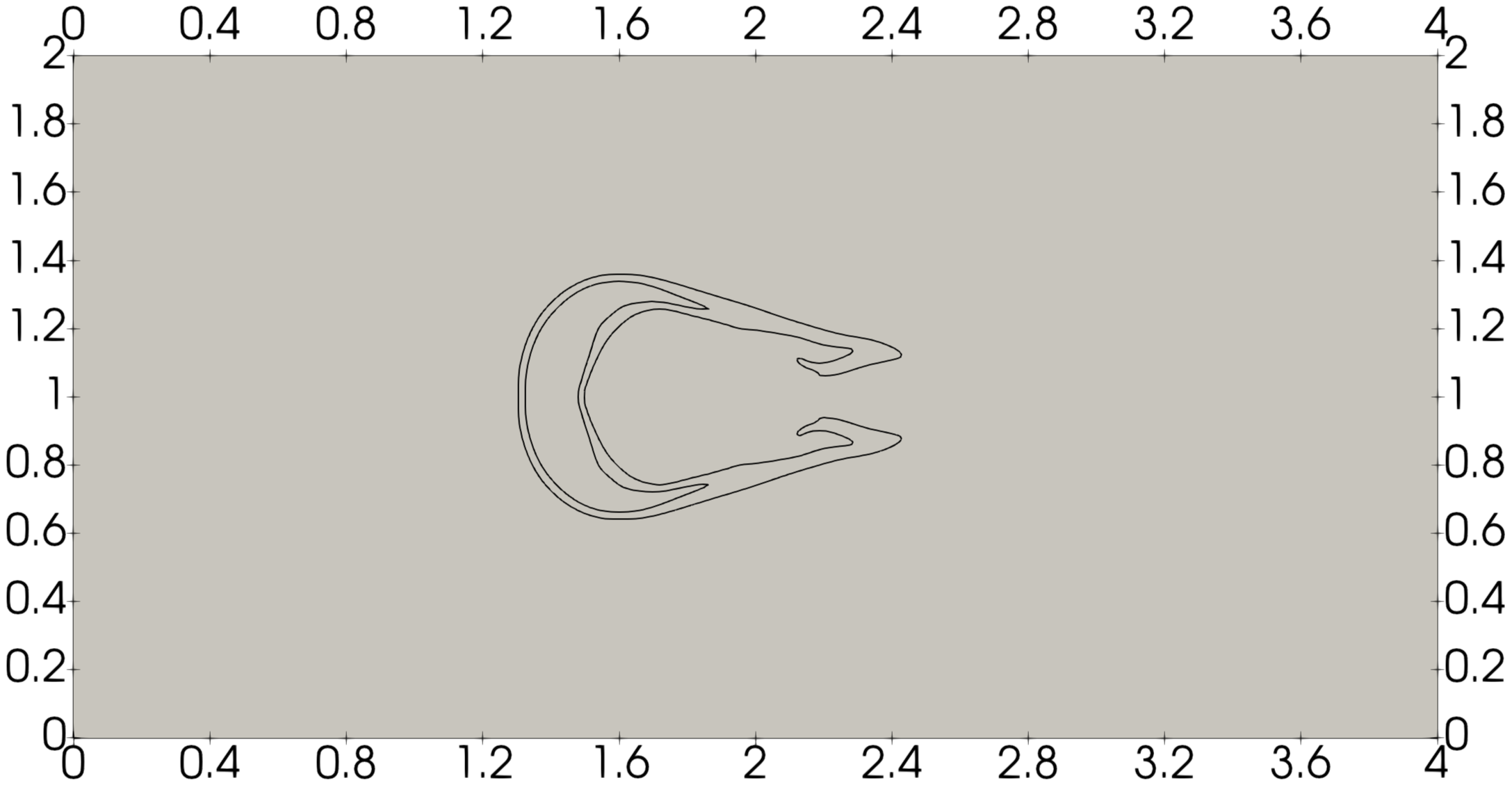}
	\end{subfigure}
	\begin{subfigure}{0.5\textwidth}
		\centering
		\includegraphics[width=0.975\textwidth]{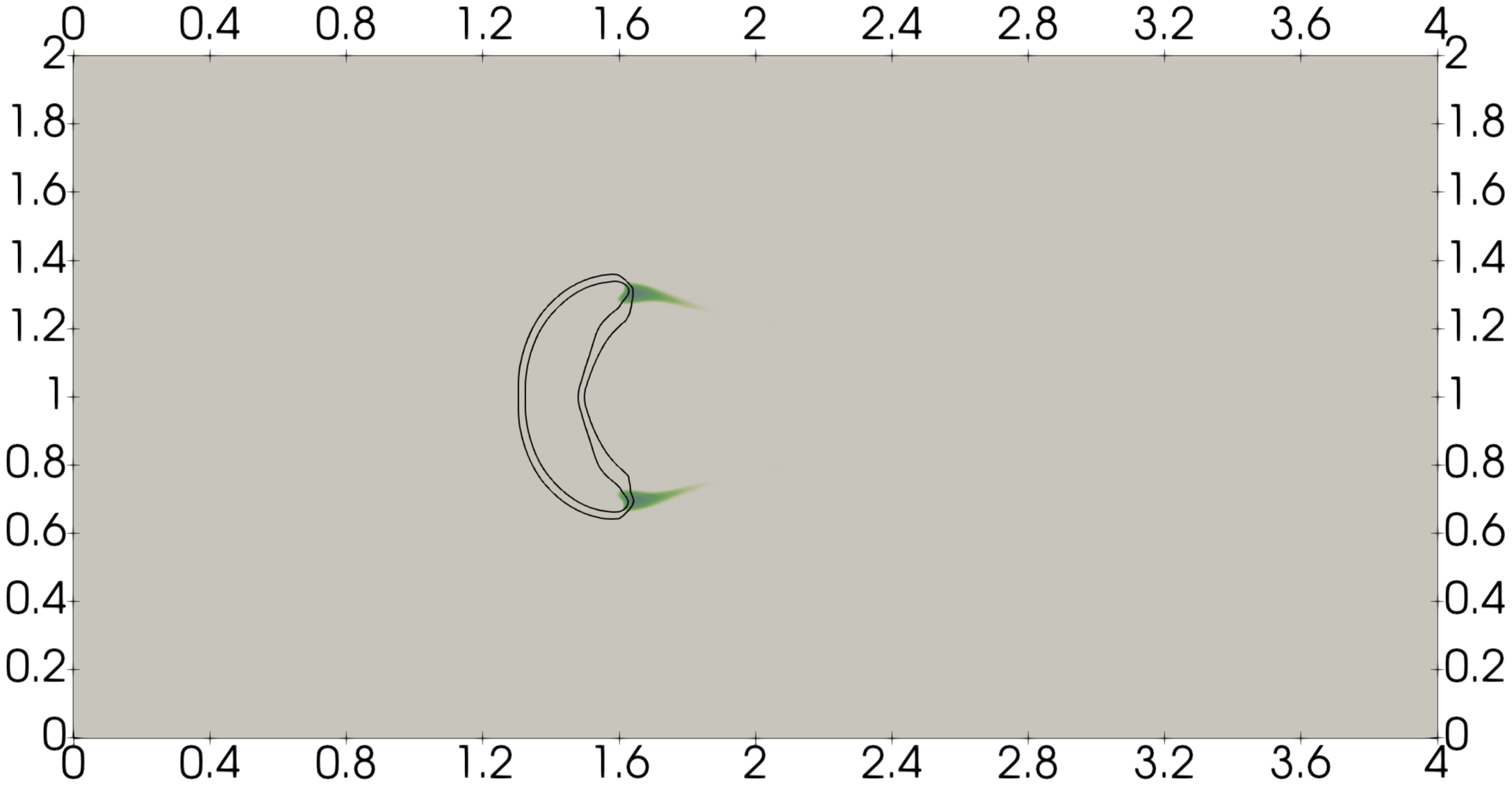}
	\end{subfigure}
	\caption{Comparison between simulations without inter-scale mass transfer (left) and with inter-scale mass transfer (right) at $t = \SI{1.25}{\second}$. Top line: black contours represent $|\grad\alpha_{\lliq}|^{2}$. Bottom line: black isolines at $\alpha_{\lliq} = \alpha_{\lliq,\mathrm{min}} = 0.01$ and $\alpha_{\lliq} = \alpha_{\lliq,\mathrm{max}} = 0.1$. The green contours show the small-scale volume fraction $\alpha_{\sliq}$.}
	\label{fig:mass_vs_no_mass}
\end{figure}

Figure \ref{fig:evolution_column} displays the time evolution of the liquid column, its progressive deformation and the development of small-scale features. 
The inter-scale mass transfer mechanism activates once the curvature exceeds the threshold $\Hmax$. This activation results in the formation of small-scale droplets as intended. The amount of transferred mass increases over time as the evolution proceeds. These results provide a first qualitative illustration of both the regularizing effect at the large scale and the atomization mechanism introduced in Section \ref{sec:model}. To further support this interpretation, we compare simulations performed with the inter-scale mass transfer activated to those obtained without activating the transfer mechanism. In the absence of inter-scale mass transfer, the interface continues to spread and develop increasingly fine structures. Eventually, the interface description breaks down, as the deformed liquid column is no longer represented by a closed interface. In this regime, the assumptions underlying the Continuum Surface Stress model for surface tension are no longer satisfied, and its physical validity can no longer be ensured. By contrast, when the mass transfer mechanism is active, the large-scale interface dynamics remains localized (Figure \ref{fig:mass_vs_no_mass}) and the interface retains its closed character. Consequently, the regularization of the large-scale interface induced by the inter-scale mass transfer mechanism enables the model to remain within the range of validity of the Continuum Surface Stress framework. Moreover, unlike alternative approaches such as phase-field or interface-sharpening techniques, which typically regularize the interface through compressive effects and thereby tend to suppress small-scale features, the present model accounts for such features, which are represented by a spray. 
As such, it provides a physically and mathematically motivated mechanism for the description of small-scale features based on a dissipative structure.
Although in this contribution a minimal model for the spray has been used, additional sub-scale dynamics may be accounted for through the introduction of additional variables in line of \cite{loison:2025}.
Finally, it must be noted that the present test case corresponds to a simplified set-up and does not allow for the validation of the model, nevertheless it still reproduces the expected physics associated with the atomization of a liquid droplet in the sheet stripping regime \cite{pilch:1987}.

We further assess the model by monitoring whether the curvature remains effectively bounded by $\Hmax$. Moreover, we consider the results obtained with another value of the cut-off length scale, i.e. $\Hmax = \SI{60}{\per\meter}$. To this end, we consider the time evolution of the quantity
\begin{equation}\label{eq:Hlig}
	H_{\mathrm{lig}} := \max_{\mathcal{C}_{1} \cap \mathcal{C}_{2}} H.
\end{equation}
In accordance with the definition of $\Hlim$ in \eqref{eq:def_Hlim_with_C}, and since the present analysis concerns a purely geometric post-processing, condition $\mathcal{C}_{3}$ is omitted. Indeed, $\mathcal{C}_{3}$ enforces the energetic admissibility of the transfer, whereas here we retain only the geometric constraints.

\begin{figure}[h!]
	\centering
	\includegraphics[width=0.7\textwidth]{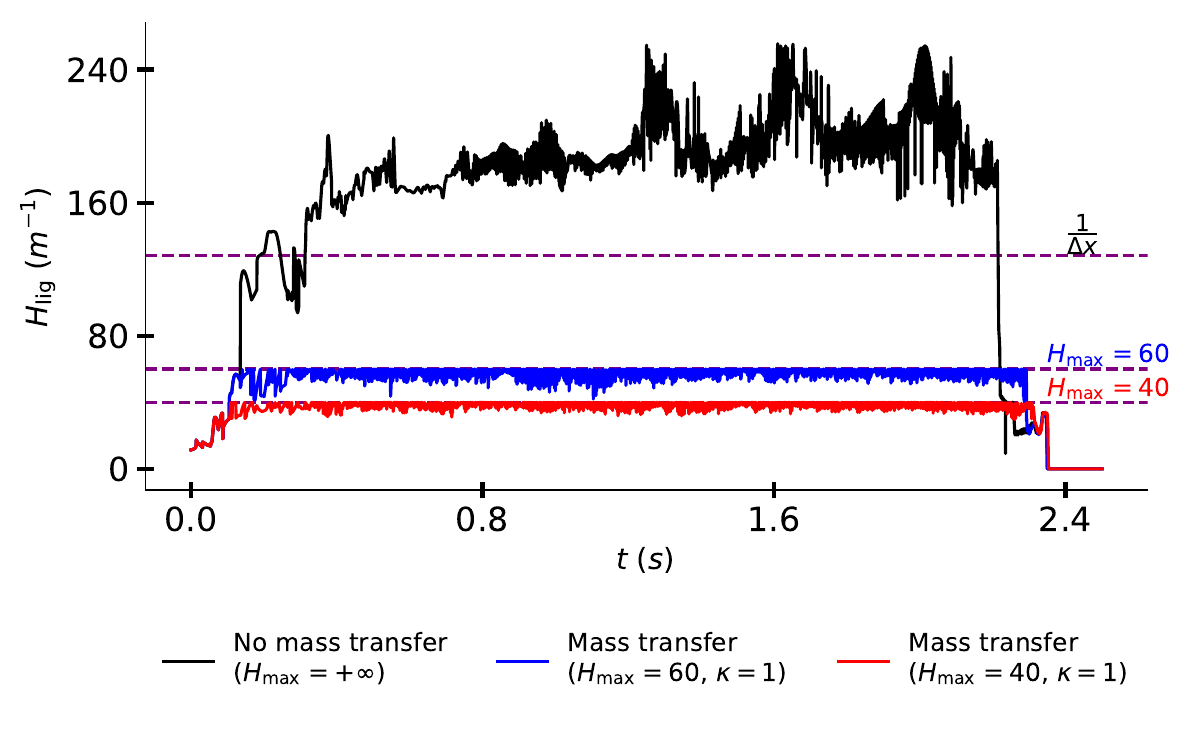}
	\caption{Time evolution of $H_{\mathrm{lig}}$ \eqref{eq:Hlig}. Black line: deactivated inter-scale mass transfer. Red line: $\Hmax = \SI{40}{\per\meter}$. Blue line: $\Hmax = \SI{60}{\per\meter}$.}
	\label{fig:Hlig}
\end{figure}

The numerical results indicate that the curvature $H_{\mathrm{lig}}$ remains bounded by $\Hmax$ (Figure \ref{fig:Hlig}). Conversely, in the absence of inter-scale mass transfer, $H_{\mathrm{lig}}$ increases and systematically exceeds $\Delta x^{-1}$. This behavior signals a loss of resolution, as curvature scales emerge that are beyond the resolving capability of the underlying mesh.

\begin{figure}[h!]
	\centering
	\includegraphics[width=0.7\textwidth]{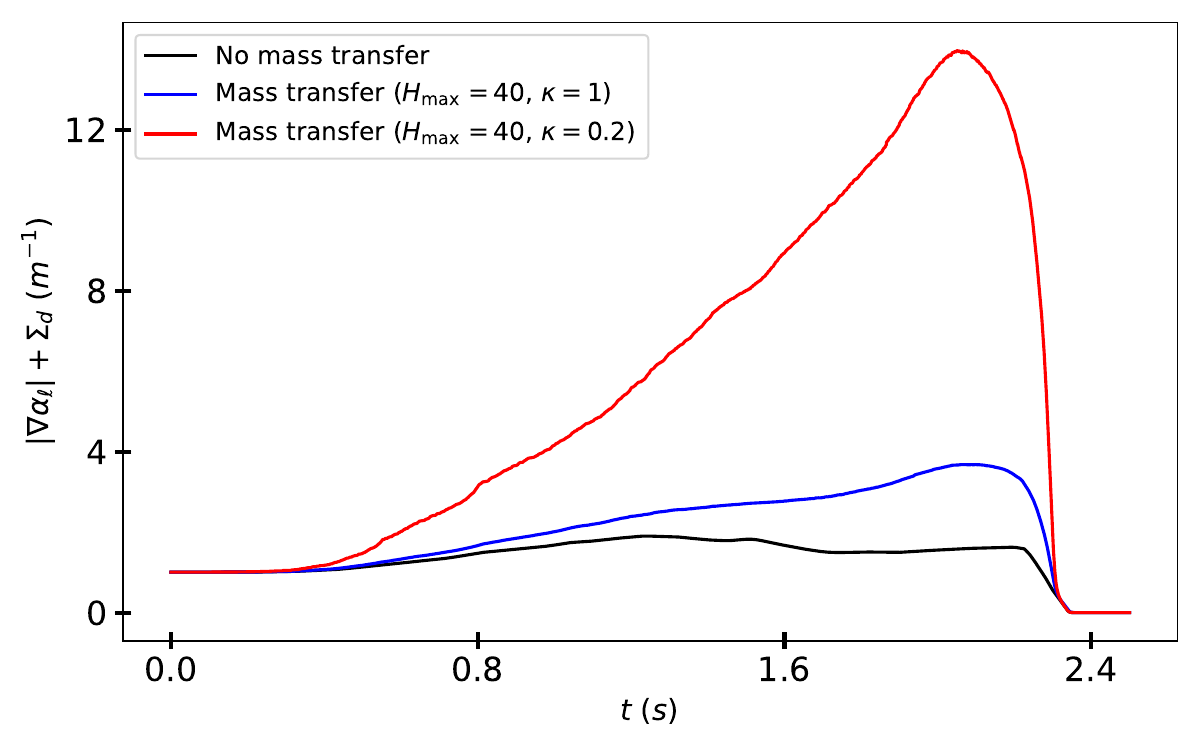}
	\caption{Time evolution of total interfacial area density. Black line: deactivated inter-scale mass transfer. Blue line: $\kappa = 1$. Red line: $\kappa = 0.2$.}
	\label{fig:area_kappa}
\end{figure}

In addition, we monitor the time evolution of the total interfacial area density, i.e. $|\grad\alpha_{\lliq}| + \Sigma_{\sliq}$. To further assess the model behavior, we also consider the case $\kappa = 0.2$. The results indicate that activating the inter-scale mass transfer leads to an increase in the total interfacial area density (Figure \ref{fig:area_kappa}). Furthermore, for lower values of $\kappa$, corresponding to an atomization which generates several smaller droplets, the total interfacial area density created is much larger than with $\kappa=1$. These observations suggest that the model introduced in Section \ref{sec:model} can be interpreted as a primary breakup mechanism.

\begin{figure}[ht!]
	\centering
	\includegraphics[trim={2cm 3cm 10cm 3cm},clip, width=0.31\linewidth]{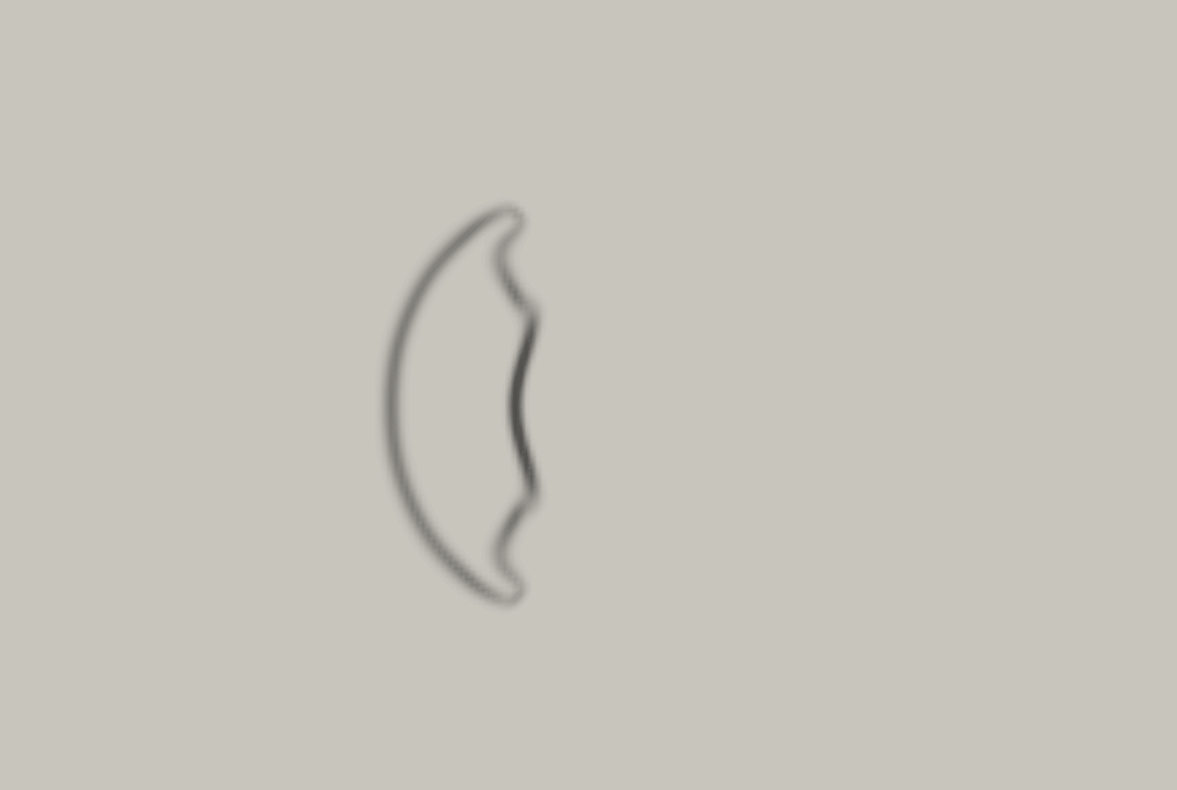}%
	\includegraphics[trim={2cm 3cm 10cm 3cm},clip, width=0.31\linewidth]{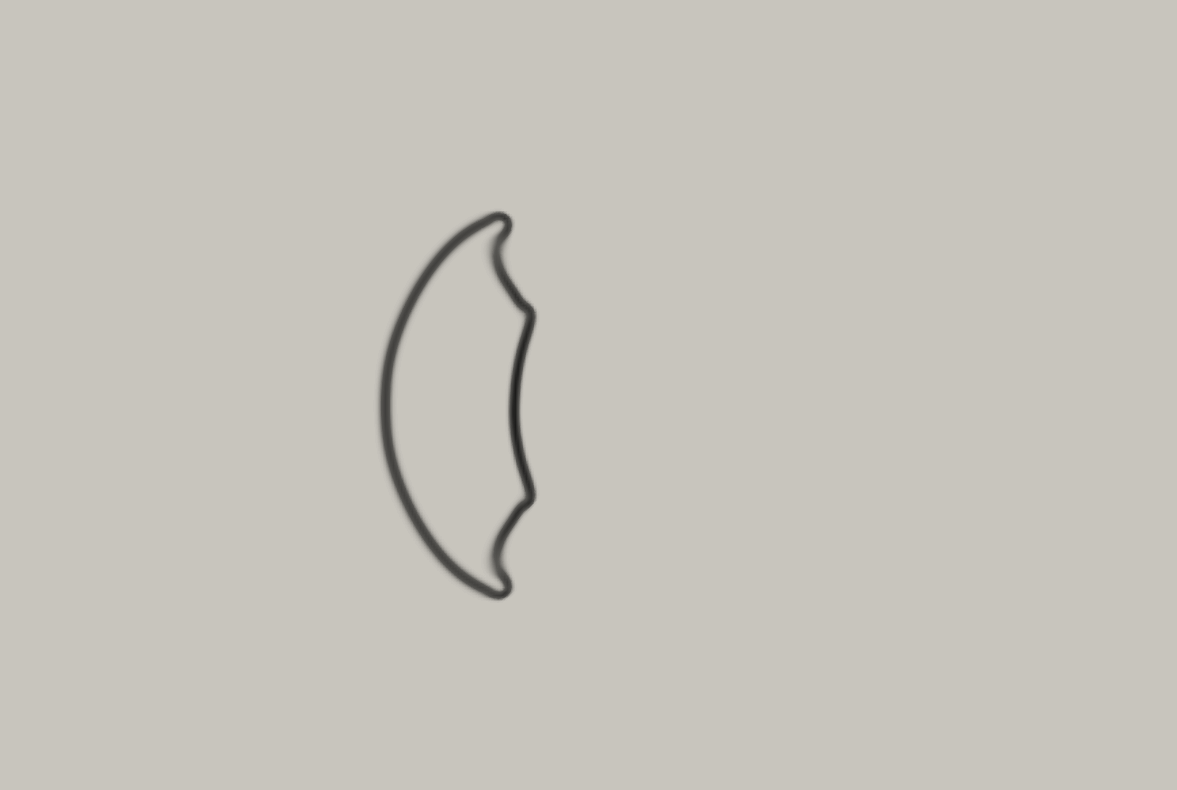}%
	\includegraphics[trim={2cm 3cm 10cm 3cm},clip, width=0.31\linewidth]{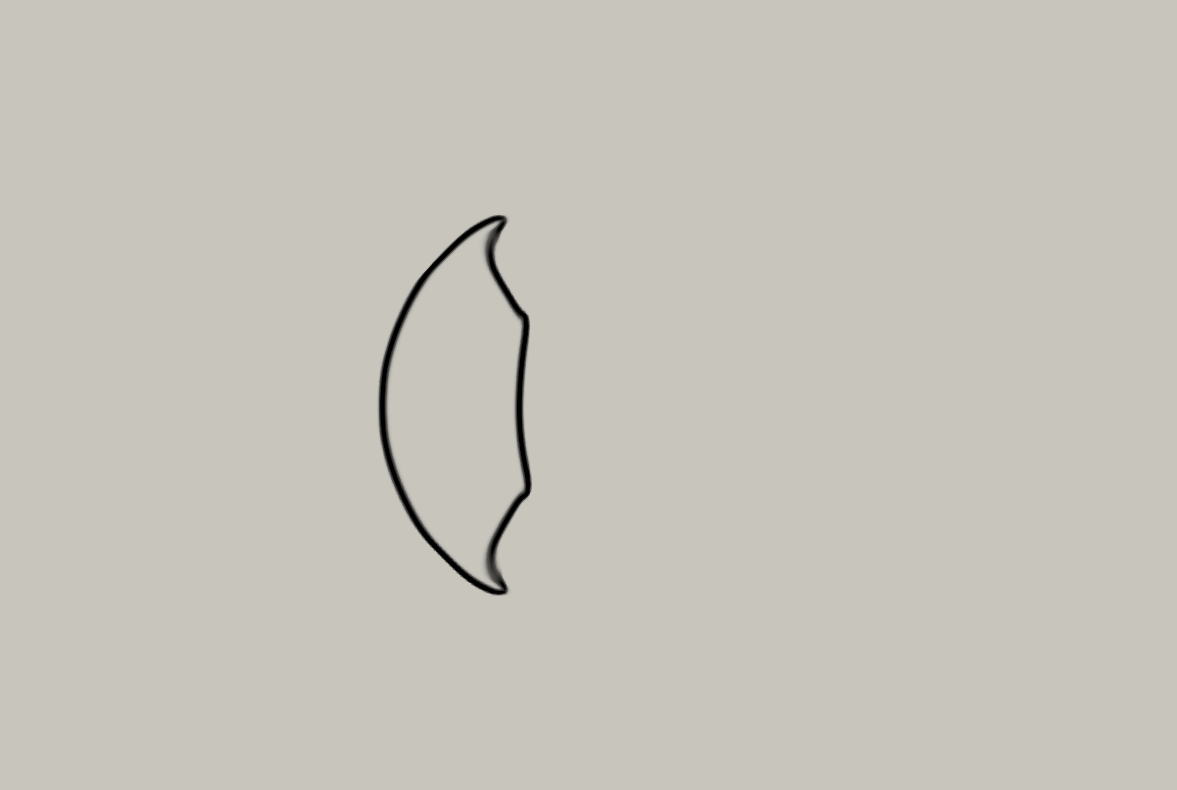}\\[-1ex]
	\includegraphics[trim={2cm 3cm 10cm 3cm},clip, width=0.31\linewidth]{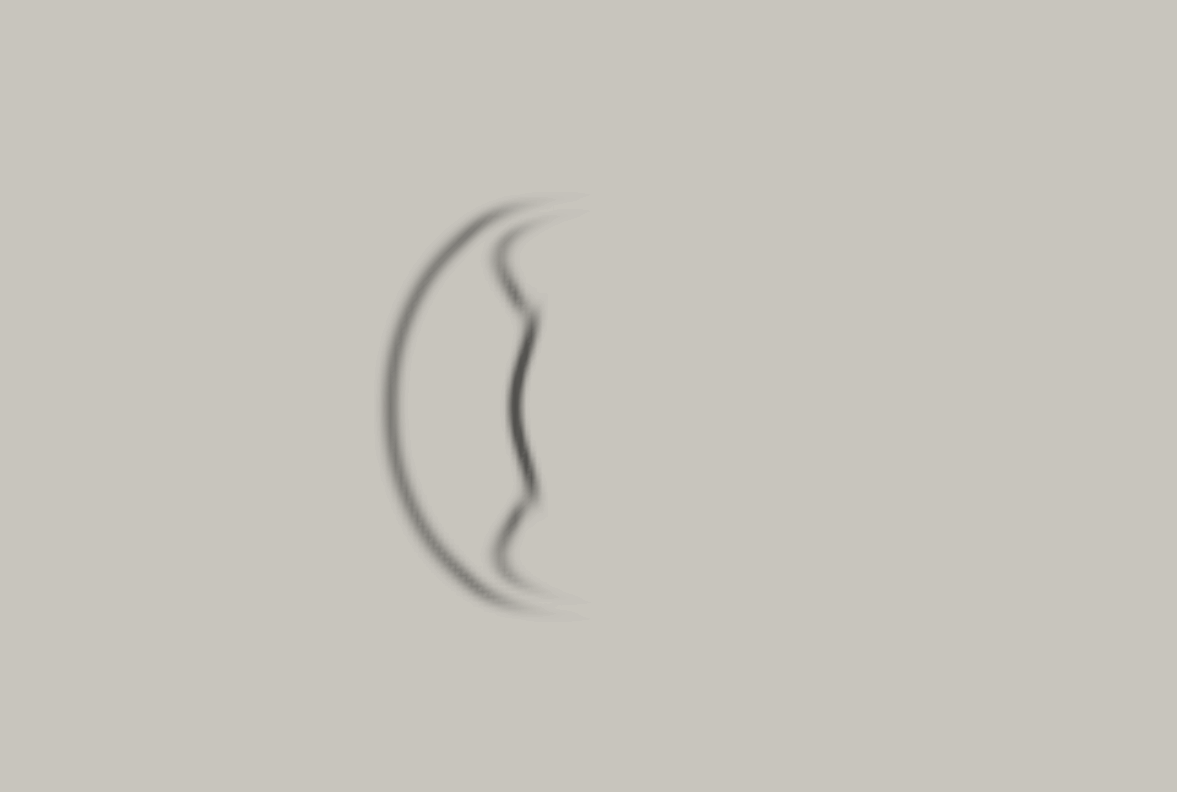}%
	\includegraphics[trim={2cm 3cm 10cm 3cm},clip, width=0.31\linewidth]{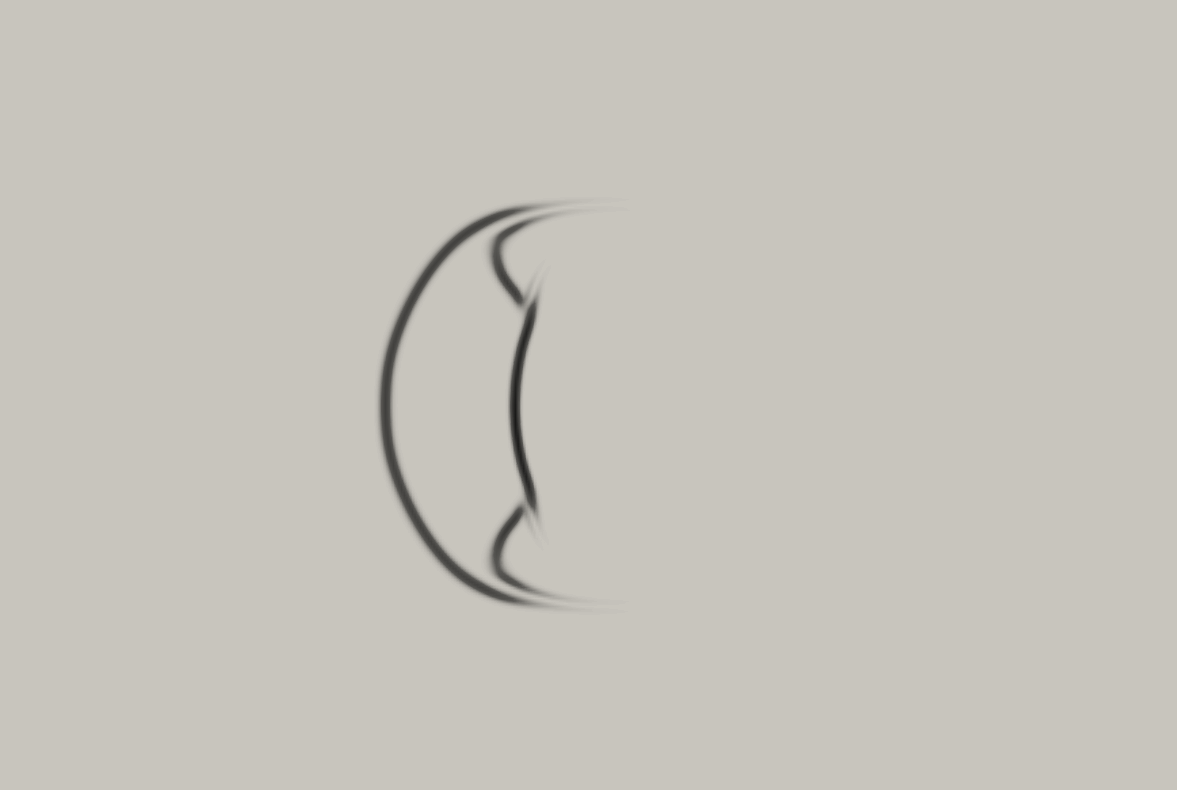}%
	\includegraphics[trim={2cm 3cm 10cm 3cm},clip, width=0.31\linewidth]{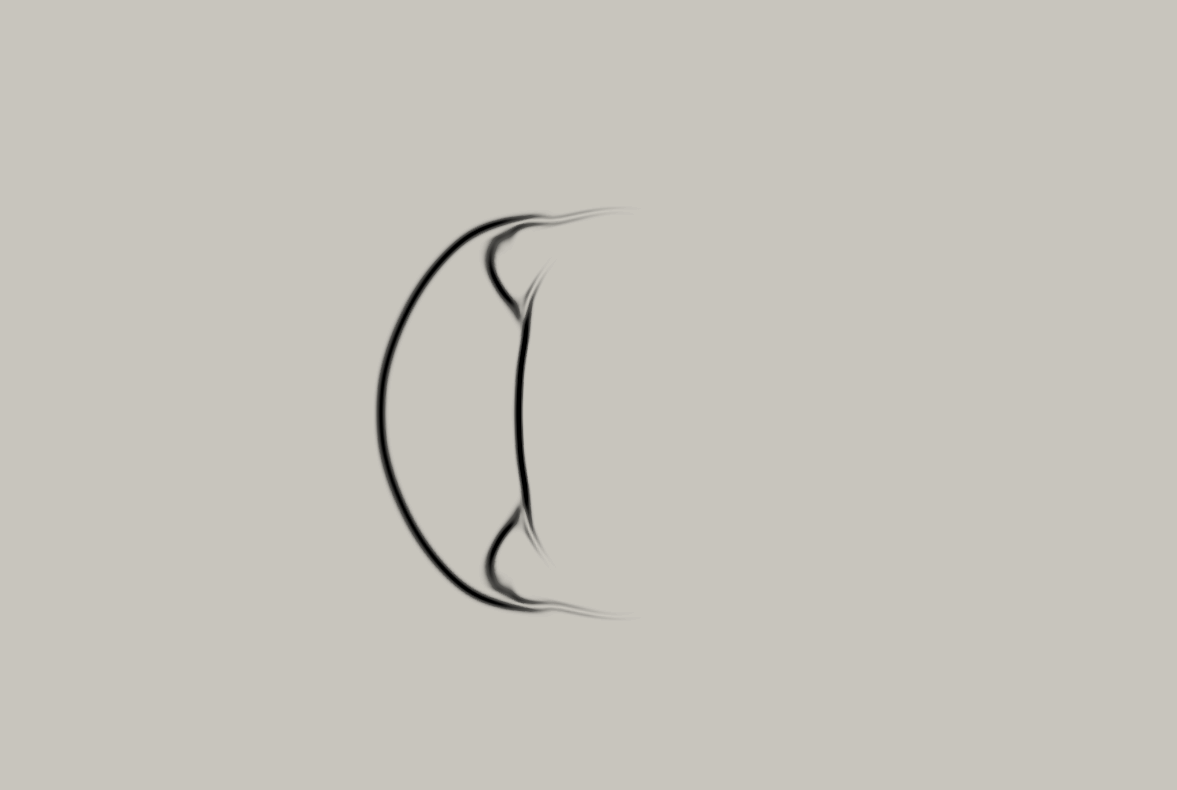}%
	\begin{tikzpicture}[remember picture, overlay]
		\node at  (-101mm,29mm) {$512\times256$};
		\node at  (-61mm,29mm) {$1024\times512$};
		\node at  (-20mm,29mm) {$2048\times1024$};
	\end{tikzpicture}
	\caption{Large-scale interface represented by $|\nabla\alpha_{\lliq}|$ at $t=\SI{0.75}{\second}$ with (top) and without (bottom) the inter-scale mass transfer using different numerical grids. Each column represents a grid as indicated by its number of cells per direction ($N_x \times N_y$).}
	\label{fig:mesh_comparison}
\end{figure}

Finally, we assess the behaviour of the model under mesh refinement. We consider two additional meshes composed of $1024 \times 512$ and $2048 \times 1024$ cells, each one corresponding to a doubling of the resolution with respect to the previous one. The results with and without inter-scale mass transfer are shown in Figure \ref{fig:mesh_comparison}. 

We observe that, in the presence of inter-scale mass transfer, the large-scale interface deformation exhibits a consistent behaviour under mesh refinement, in the sense that the resolved interface retains the same macroscopic shape while becoming progressively less diffused as the mesh is refined. The three meshes are able to capture the large-scale structure as long as interfacial curvatures remain controlled.

In contrast, in the absence of the inter-scale mass transfer mechanism and of the associated interface regularization, the sustained stretching of the interface leads to the formation of progressively finer and deformed filaments, and eventually an unclosed interface, regardless of the numerical resolution. This behaviour is also consistent with what is commonly observed in two-phase flow models, including incompressible Navier--Stokes formulations with level-set representations, where, for weak surface tension regimes, the interface may develop physically questionable filamentation \cite{hysing:2009}. In such cases, the occurrence of interface fragmentation is typically strongly dependent on numerical parameters (see, e.g., \cite{orlando:2024}), rather than being underpinned by a well-defined mathematical structure or a controlled analytical mechanism.

The source terms introduced in the present model, which are derived from a dissipative mathematical structure, provide a principled large-scale interface regularization mechanism for atomizing flows as well as a controlled generation of small-scale structures. This, in turn, ensures a more robust and mesh-consistent interface behaviour, which is potentially crucial for reliable predictive simulations in practical applications.

\section{Conclusions}\label{sec:conclusions}

A novel two-scale model allowing for the transition from the separate interface regime to the disperse phase regime for two-phase flows has been proposed. Whereas previously developed strategies often rely on the numerical coupling between different models, tailored for specific regimes, the present models allows for a unified description of the flow, with a consistent description of capillary forces.

 The model relies on the introduction of a grid-independent length scale which serves as a curvature threshold for the large-scale interface. When the local curvatures reach the threshold, the inter-scale mass transfer process activates. In particular, this leads to a local and dissipative regularization of the large-scale interface. As the small scale features are represented by a spray of droplets, the inter-scale mass transfer is described via an atomization process. 
 The unified model is mathematically and thermodynamically consistent and paves the way for both a robust and efficient numerical strategy, as well as more mathematically oriented investigations, while opening new perspectives in terms of realistic applications.

A numerical method has thus been proposed and a numerical proof of concept in the form of a two-dimensional test case has allowed to demonstrate the key features of the proposed approach, namely the inter-scale mass transfer and its regularization properties. In particular, we have shown how the regularization of the large-scale interface, induced by the inter-scale mass transfer process, allows the model to remain within the domain of validity of the widely used Continuum Surface Stress model for surface tension. Without such an approach, interface deformations arising in complex flows may render the interface inadequately resolved, thereby undermining the physical validity of the surface tension model.

The promising results of this approach motivate its further development, as several extensions are needed to address more realistic configurations. First, the model has been derived in the isothermal setting and thus its extension to full thermodynamics is necessary in order to properly account for phenomena such as phase change or combustion. Its extension into a multi-temperature model which accounts for thermal non-equilibrium between the phases is a work in progress which will lead to a follow-up contribution \cite{haegeman:2025,phd_Haegeman}. Second, as discussed in Section \ref{sec:model}, the lifting of the single-velocity assumption will be a necessary extension in order to provide the energy required to trigger the atomization process, without compromising the conservation of momentum. To do so, it is necessary to account for either velocity non-equilibrium or sub-scale velocity fluctuations as in \cite{haegeman_AllTopology:2025} or \cite{haegeman_RelVel:2025}. Consequently, the proposed model represents an important building block for the modelling of atomizing flows. Moreover, since the proposed breakup mechanism relies on a physically grounded criterion rather than on \emph{ad hoc} numerical parameters, this contribution represents a step towards the development of models amenable to mathematical analysis and supporting convergent numerical simulations. 

\backmatter

\bmhead{Supplementary information} The source code and data needed to reproduce the numerical results presented in this paper are available in our reproducibility repository \url{https://github.com/hpc-maths/2026_06_two_scale_isothermal}.

\bmhead{Acknowledgements}

This work has been supported by the CIEDS project OPEN NUM DEF (PI L. Gouarin, M. Massot, T. Pichard) as well as the HPC@Maths Initiative (PI L. Gouarin and M. Massot) of the Fondation {\'E}cole polytechnique. W.H. also acknowledges the Agence Innovation D{\'e}fense and ONERA for its support through a PhD grant. The authors also acknowledge Cl{\'e}ment Le Touze and Jo{\"e}l Dupays for interesting discussions. 

\section*{Declarations}

\bmhead{Conflicts of Interest} The authors do not have any other competing interests to declare

\bmhead{Data Availability Statement} The data used in this contribution may be reproduced using the code repository provided in the Supplementary Information section or can be made available upon request.

\begin{appendices}

\section{Impact of small-scale compressibility}\label{app:small-scale_compressibility}

\begin{figure}[!h!]
\centering
\includegraphics[width=0.5\linewidth]{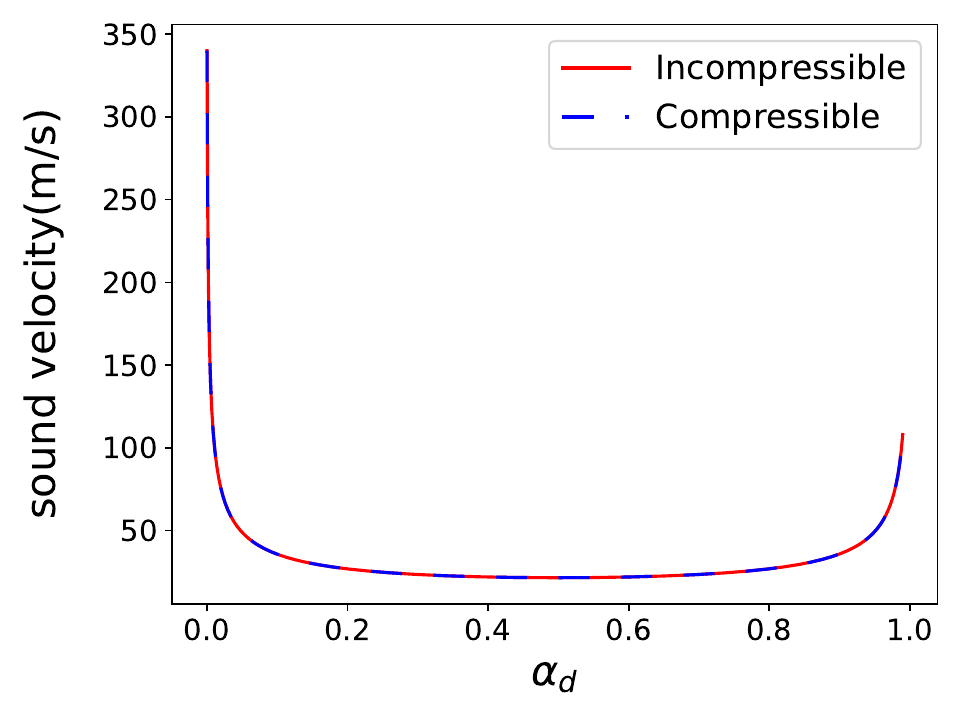}
\caption{Comparison for $\alpha_\sliq\in[0,\,0.99]$, of the mixture sound velocities \eqref{eq:mixture_sound_velocity_incompressible} and \eqref{eq:mixture_sound_velocity_compressible} for the disperse droplets model \eqref{syst:comparison_compressible_incompressible_droplets} assuming incompressible (\textcolor{red}{red} full line) or compressible (\textcolor{blue}{blue} dashed line) droplets respectively.}
\label{fig:compar_c_compressible_incompressible}
\end{figure}

In this appendix we estimate the impact of the compressibility of the small-scale droplets on the propagation of pressure waves in the dispersed media. To simplify the demonstration, we momentarily neglect the large-scale liquid and surface tension. The Lagrangian of the system then reduces to
\begin{equation}
\Lag = \frac{1}{2}\rho\vel^2 - \rho Y_\gas f_\gas\pth{\frac{\rho Y_\gas}{\alpha_\gas}} - \rho Y_\sliq f_\sliq\pth{\frac{\rho Y_\sliq}{\alpha_\sliq}},\label{eq:lagrangian_compressible_incompressible}
\end{equation}
where now $Y_\gas = 1 - Y_\sliq$ and $\alpha_\gas = 1 - \alpha_\sliq$, as $\alpha_\lliq=0$. The generic Stationary Action Principle framework presented in Sec. \ref{sec:methodology} is then applied where we impose the transport of mass fractions, i.e. $Y_\sliq\in\Bset$, to enforce the mass conservation constraints. The compressible model is then obtained by setting $\alpha_\sliq\in\Xiset$, i.e. the droplet volume fraction has its independent variations in the variational principle, while the incompressible droplet model is then obtained by imposing 
\begin{equation}
\Dt \rho_\sliq = 0  \quad\Longleftrightarrow\quad \partial_t\alpha_\sliq + \nabla\cdot\pth{\alpha_\sliq \vel} = 0,
\end{equation}
 i.e. $\alpha_\sliq/\rho\in\Bset$. Doing so, we obtain the following two models
\begin{subequations}\label{syst:comparison_compressible_incompressible_droplets}
\begin{align}
\Dt Y_\sliq  = 0,&\\
\partial_t \rho + \nabla\cdot\pth{\rho\vel}  = 0,&\\
\partial_t\pth{\rho\vel} + \nabla\cdot\pth{\rho\vel\otimes\vel + \peff \Id}  = 0,&\\
\left\{\begin{array}{r}
\partial_t\alpha_\sliq + \nabla\cdot\pth{\alpha_\sliq\vel} = 0, \\
p_\sliq - p_\gas = 0, 
\end{array}\right. \hspace{-3pt}&
\begin{array}{l}
 \quad\text{(incompressible droplets)}, \\
  \quad\text{(compressible droplets)} 
\end{array}
\end{align}
\end{subequations}
We then have that $\peff=p_\gas$ in the case of incompressible droplets, while for the compressible droplets, we have $\peff=\alpha_\gas p_\gas + \alpha_\sliq p_\sliq$, but owing to the pressure equilibrium, it also reduces to $\peff=p_\gas$. Thus, in both cases, we recover the fact that it is the gas' pressure gradient that drives the flow. \\
It may be shown that both models are hyperbolic. In the one-dimensional case, the models have a convective wave $\lambda=u$ that is simple for the compressible case and double for the incompressible case. In both cases, the acoustic waves are simple and are given by $\lambda = u\pm c_{\text{incomp}}$, and $\lambda=u\pm c_{\text{comp}}$, with 
\begin{subequations}
\begin{align}
\frac{1}{\rho c_{\text{incomp}}^2} & = \frac{\alpha_\gas}{\rho_\gas c_\gas^2},\label{eq:mixture_sound_velocity_incompressible}\\
\frac{1}{\rho c_{\text{comp}}^2} & = \frac{\alpha_\gas}{\rho_\gas c_\gas^2} + \frac{\alpha_\sliq}{\rho_\sliq c_\sliq^2},\label{eq:mixture_sound_velocity_compressible}
\end{align}
\end{subequations}
for the incompressible and compressible cases respectively. We recover the mixture sound velocity known as Wood's sound velocity \cite{wood:1930}, with and without the contribution associated with the droplets for the compressible and incompressible case respectively. In realistic applications, such as atomization of fuel injection in combustion chambers, the disperse volume fraction remains relatively small. Moreover, if $\alpha_\sliq$ becomes large enough, then droplets will coalesce and new large-scale structure will form, which requires an inter-scale mass transfer from the small to the large scale which is not considered here, therefore, our model is valid only $\alpha_\sliq \leq \alpha_{\sliq,\max}$, with say $\alpha_{\sliq,\max}\leq0.5$. Over this range, the mixture sound velocities \eqref{eq:mixture_sound_velocity_incompressible} and \eqref{eq:mixture_sound_velocity_compressible} are quasi identical for typical flow conditions, as shown on Fig. \ref{fig:compar_c_compressible_incompressible}, where we used $\rho_\gas=1$ \unit{\kilo\gram\per\cubic\metre}, $\rho_\sliq=1000$ \unit{\kilo\gram\per\cubic\metre}, and  $c_\gas=340$ \unit{\metre\per\second}, $c_\sliq=1400$ \unit{\metre\per\second}. With these values, a $1\%$ relative difference  between \eqref{eq:mixture_sound_velocity_incompressible} and \eqref{eq:mixture_sound_velocity_compressible} requires $\alpha_\sliq>0.99$, and thus small-scale compressibility does not have any significant effect on the propagation of pressure waves in the disperse region.

The same conclusions still hold of one accounts for small-scale surface tension. Indeed, to do so, one adds the surface energy $\sigma\Sigma_\sliq$ to the Lagrangian \eqref{eq:lagrangian_compressible_incompressible} and impose the interfacial area density equation \eqref{eq:IAD_model} through the transported auxiliary variable $z_\sliq = \rho_\sliq^{2/3}\Sigma_\sliq/\rho$. In the incompressible case, the interfacial area density equation becomes a simple conservation law as eq. \eqref{eq:IAD_model}'s right-hand side vanishes. The Stationary Action Principle then yields system \eqref{syst:comparison_compressible_incompressible_droplets} to which the interfacial area density equation \eqref{eq:IAD_model} is added. The definition of $\peff$ is unaltered for the incompressible case, i.e. $\peff =p_\gas$. For the compressible case, we obtain $\peff = \alpha_\gas p_\gas +\alpha_\sliq p_\sliq -\tfrac{2}{3}\sigma\Sigma_\sliq$, however the pressure equilibrium equation is replaced with the small-scale Laplace law \eqref{eq:small_scale_laplace} and thus we recover $\peff=p_\gas$ once more. The models remain hyperbolic and see the multiplicity of their convective eigenvalue increased by one. For the incompressible model, the acoustic eigenvalues remain the same, while for the compressible model, one obtains \eqref{eq:mixture_sound_velocity_compressible} but with the modified droplet sound velocity given by $c_{\sliq,\text{eff}}^2 = c_\sliq^2-\tfrac{2}{9}\sigma\Sigma_\sliq/(\alpha_\sliq\rho_\sliq)$. For spherical droplets with radius $r_\sliq$, we have $c_{\sliq,\text{eff}} = c_{\sliq}\sqrt{1-\tfrac{2}{3}\sigma/(\rho_\sliq c_\sliq^2 r_\sliq)}$. Keeping the same reference values for the droplet density and sound velocity, and using as reference value $\sigma=0.073$ \unit{\newton\per\metre}, we have that a $1\%$ relative difference between $c_{\sliq}$ and $c_{\sliq,\text{eff}}$ requires a droplet radius such that $r_\sliq \leq 1.25\cdot10^{-9}$  \unit{\metre}, which is much smaller than the typical droplet radii.

\section{Weak hyperbolicity of the augmented model}
\label{app:hyperbolicity}

Without source terms, the augmented model, where $\w = \grad\alpha_{\lliq}$ is raised to the status of independent variable, reads
\begin{subequations}
\begin{align}
	\Dt \alpha_{\gas} &= 0, \\
	\Dt z_{\sliq} &= 0, \\
	\Dt Y_{\lliq} &= 0, \\
	\Dt Y_{\sliq} &= 0, \\
	\Dt \w + \pth{\grad\vel}\w &= \bm{0}, \\
	\Dt \rho + \rho\dive\vel &= 0, \\
	\Dt \vel + \rho^{-1}\dive\pth{\peff\Id - \sigma\bm{\Omega}} &= \bm{0},
\end{align}
\end{subequations}
with the effective pressure $\peff$ given by \eqref{eq:effective_pressure}, and with $\bm{\Omega}$ defined as
\begin{equation}
	\bm{\Omega} = |\w|\pth{\Id - \frac{\w \otimes \w}{|\w|^{2}}}.
\end{equation}
Denoting $\bm{Q} = (\alpha_{\gas}, z_\sliq, Y_{\lliq}, Y_{\sliq}, \w^{\top}, \rho, \vel^{\top})^{\top}$, the augmented system may be written in quasilinear form which yields
\begin{equation}
	\partial_{t}\bm{Q} + \sum_{i=1}^{3}\bm{A}_{i}\pth{\bm{Q}}\partial_{x_{i}}\bm{Q} = \bm{0}.
\end{equation}
For a given direction $\bm{\omega} \in \mathbb{S}^{2}$, the matrix $\mathbf{A}(\bm{\omega}) = \sum_{i=1}^{3}\omega_{i}\mathbf{A}_{i}$ reads
\begin{equation}
\hspace*{-12pt}\mathbf{A}_{\omega}= u_{\omega}\Id_{11} +
\brck{
\begin{tblr}{
colspec={cccc}, 
vline{4} = {1-3}{dashed},
vline{2-4} = {4-5}{dashed},
hline{4} = {1-4}{dashed},
hline{2,3} = {4}{dashed}}
\SetCell[r=3,c=3]{c} \bm{0}_{8 \times 8} & & & \bm{0}_{4 \times 3} \\
& & & \bm{\omega} \otimes \w \\
& & & \rho\bm{\omega}^{\top} \\
\SetCell[r=2]{c} \bm{\omega} \otimes \bm{X}_{4} & \frac{\sigma}{\rho}\Big[n_{\omega}\pth{\Id_{3} - \bm{n} \otimes \bm{n}}  & \SetCell[r=2]{c} \frac{c_{\text{f,eff}}^{2}}{\rho}\bm{\omega} & \SetCell[r=2]{c} \bm{0}_{3 \times 3} \\
 & + \bm{n} \otimes \bm{\omega} - \bm{\omega} \otimes \bm{n}\Big] &  & 
\end{tblr}}.
\end{equation}
Here, the following notations have been used, $\bm{n} = (n_{1}, n_{2}, n_{3})^{\top} := \w/|\w|$ denotes the interface normal, while $c_{\text{f,eff}}$ is the effective frozen sound velocity given by \eqref{eq:effective_frozen_sound_velocity} and we have also defined $X_{4} = (X_{\alpha_{\gas}},X_{z_{\sliq}},X_{Y},X_{Y})^{\top}$, with
\begin{subequations}
	\begin{align}
		X_{\alpha_{\gas}} &= \rho^{-1}\brck{\pth{p_{\gas} - \rho_{\gas}c_{\gas}^{2}} - \pth{p_{\liq,\text{eff}} - \rho_{\liq}c_{\liq,\text{eff}}^{2}}}, \\
		X_{z_\sliq} &=  -\tfrac{2}{3}\tfrac{\sigma}{\rho_{\liq}^{2/3}},\\
		X_{Y} &= c_{\liq,\text{eff}}^{2} - c_{\gas}^{2} + \tfrac{2}{3}\tfrac{\sigma\Sigma_{\sliq}}{\alpha_{\liq}\rho_{\liq}},
	\end{align}
\end{subequations}
with $p_{\liq,\text{eff}} = p_{\liq} - \tfrac{2}{3}\sigma\Sigma_{\sliq}/\alpha_{\liq}$ and $c_{\liq,\text{eff}}^2 = c_{\liq}^{2} - \tfrac{2}{9}\sigma\Sigma_{\sliq}/(\alpha_{\liq}\rho_{\liq})$.

Owing to the system's rotational invariance, we may study its hyperbolicity in the $x-$direction only. The eigenvalues $\lambda$ of $\bm{A}_{1}$ are the roots of its characteristic polynomial. Introducing the non-dimensional eigenvalues $\Lambda = (\lambda - u_{1})/c_{\text{f,eff}}$, and a non-dimensional surface energy $\Adimsurf = \sigma|\w|/(\rho c_{\text{f,eff}}^{2}) \geq 0$, we have that
\begin{equation}
	\Lambda^{7}\acc{ \Lambda^{4} - \brck{1 + \Adimsurf\pth{1 - n_{1}^{2}} }\Lambda^{2}  + \Adimsurf\pth{1 - n_{1}^{2}}^{2}} = 0.
\end{equation}
It then follows that the system's eigenvalues in the $x-$direction can be explicitly computed and are all real. Moreover, owing to the rotational invariance, we may then express the system's eigenvalues in any direction $\bm{\omega} \in \mathbb{S}^{2}$. Indeed, denoting $u_{\bm{\omega}} := \vel \cdot \bm{\omega}$, and $\theta$ as the angle formed between the interface's normal $\bm{n}$ and $\bm{\omega}$, i.e. such that $\bm{n} \cdot \bm{\omega} = \cos(\theta)$, we then have that the system's eigenvalues in the $\bm{\omega}-$direction read
\begin{subequations}
\begin{align}
	\lambda_{\text{conv}} &= u_{\bm{\omega}}, \\
	\lambda_{\text{ac}}^{\pm} &= u_{\bm{\omega}} \pm \frac{c_{\text{f,eff}}}{\sqrt{2}}\sqrt{1 + \Adimsurf\sin^{2}(\theta) + \sqrt{\pth{1 - \Adimsurf\sin^{2}(\theta)}^{2} + 4\Adimsurf\cos^{2}(\theta)\sin^{2}(\theta)}}, \\
	\lambda_{\text{cap}}^{\pm} &= u_{\bm{\omega}} \pm \frac{c_{\text{f,eff}}}{\sqrt{2}}\sqrt{1 + \Adimsurf\sin^{2}(\theta) - \sqrt{\pth{1 - \Adimsurf\sin^{2}(\theta)}^{2} + 4\Adimsurf\cos^{2}(\theta)\sin^{2}(\theta)}}.
\end{align}
\end{subequations}
These exactly correspond to \eqref{eq:augmented_syst_eigenvalues}. The acoustic eigenvalues are simple, as are the capillary eigenvalues except when $\theta\in\pi\mathbb{Z}$, when they coincide with the convective ones. The eigenvectors $\bm{r}_{\text{conv}}$ associated to the convective eigenvalue are
\begin{multline}\label{eq:convective_eigenvectors}
	\bm{r}_{\text{conv}} \in \mathrm{Span} \left(
	\begin{bmatrix}
		\bm{e}_{1} \\ \bm{0}_{3 \times 1} \\ -\tfrac{\rho}{c_{\text{f,eff}}^{2}}X_{\alpha_{\gas}} \\ \bm{0}_{3 \times 1}
	\end{bmatrix},
	\begin{bmatrix}
		\bm{e}_{2} \\ \bm{0}_{3 \times 1} \\ -\tfrac{\rho}{c_{\text{f,eff}}^{2}}X_{z_{\sliq}} \\ \bm{0}_{3 \times 1}
	\end{bmatrix},
	\begin{bmatrix}
		\bm{e}_{3} \\ \bm{0}_{3 \times 1} \\ -\tfrac{\rho}{c_{\text{f,eff}}^{2}}X_{Y} \\ \bm{0}_{3 \times 1}
	\end{bmatrix},
	\begin{bmatrix}
		\bm{e}_{4} \\ \bm{0}_{3 \times 1} \\ -\tfrac{\rho}{c_{\text{f,eff}}^{2}}X_{Y} \\ \bm{0}_{3 \times 1}
	\end{bmatrix},\right.
	\\
	\left.
	\begin{bmatrix}
		\bm{0}_{4 \times 1} \\ \pth{1 - (\bm{n}^{\top}\bm{\omega})^{2}}\bm{n} - (\bm{n}^{\top}\bm{\omega})\bm{\omega} \\ \tfrac{\sigma}{c_{\text{f,eff}}^{2}} \pth{1 - (\bm{n}^{\top}\bm{\omega})^{2}} \\ \bm{0}_{3 \times 1} 
	\end{bmatrix},
	\begin{bmatrix}
		\bm{0}_{4 \times 1} \\ \bm{0}_{3 \times 1} \\ 0 \\ \bm{a}
	\end{bmatrix}, \bm{a} \in \{\bm{\omega},\bm{n}\}^{\perp}
	\right)
\end{multline}
with $\bm{e}_{k}$ the $k^{\text{th}}$ vector of the canonical basis of $\mathbb{R}^{4}$. In the case $\theta \notin \tfrac{\pi}{2}\mathbb{Z}$, we have that ${\bm{\omega},\bm{n}}^{\perp}$ is of dimension $1$ and thus we obtain six independent eigenvectors. As the convective eigenvalue is a root of multiplicity $7$, one eigenvector is missing. In the direction normal to the interface, i.e. $\bm{\omega} = \pm\bm{n}$ and $\theta \in \pi\mathbb{Z}$, we have that ${\bm{\omega},\bm{n}}^{\perp}$ is of dimension $2$ so we obtain $7$ independent eigenvectors but since in this case the capillary eigenvalues coincide with the convective one, they are of multiplicity $9$ and thus two eigenvectors are missing. Finally, in the direction tangential to the interface, i.e. $\bm{n}^{\top}\bm{\omega} = 0$ and $\theta \in \tfrac{\pi}{2} + \pi\mathbb{Z}$, eq. \eqref{eq:convective_eigenvectors} yields $6$ independent eigenvectors but a seventh may be found and reads
\begin{equation}
	\begin{bmatrix}
		\bm{0}_{4 \times 1} & (\bm{n} \times \bm{\omega})^{\top} & 0 & \bm{0}_{3 \times 1}
	\end{bmatrix}^{\top},
\end{equation}
and thus in this particular case the system is hyperbolic. Moreover, we have that $\nabla_{\bm{Q}}\lambda_{\text{conv}} = (0,\ldots,0,\bm{n}^{\top})^{\top}$ and thus we have that $\nabla_{\bm{Q}}\lambda_{\text{conv}} \cdot \bm{r}_{\text{conv}} = 0$ for any eigenvector $\bm{r}_{\text{conv}}$. 

\section{Two-scale thermodynamics}\label{app:two-scale thermodynamics}

In this appendix, we prove the (mathematical) entropy balance equations when source terms are added to the system, in particular \eqref{eq:dissipative_relax_total_energy} and \eqref{eq:dissipative_total_energy_balance}. In the absence of source terms, the entropy equation \eqref{eq:total_energy_conservation} results from the variational framework as it corresponds to the conservation law satisfied by the Hamiltonian \eqref{eq:hamiltonian_eq} which has been proven in \cite{haegeman_GenSAP:2025}.

The systems presented in the previous sections are expressed in terms of the partial masses $m_\flat$, with $\flat=\gas,\lliq,\sliq$, and the volume fraction of the large-scale liquid $\alpha_\lliq$.  For thermodynamic computations, we first introduce the auxiliary variable $\w=\nabla\alpha_\lliq$ as an independent variable so as to obtain an expression for $\Etot$ which does not involve any derivatives. Next, it is more practical to use the total density $\rho$, liquid mass fractions $Y_\lliq$ and $Y_\sliq$, and the gas volume fraction $\alpha_\gas$ as working variables. Doing so, we have
\begin{multline}
\Etot = \frac{1}{2}\vel^2 + Y_\liq f_\liq\pth{\frac{\rho Y_\liq}{\alpha_\liq}} + Y_\gas f_\gas\pth{\frac{\rho Y_\gas}{\alpha_\gas}}  + \sigma|\w| + \sigma\rho^{1/3}\pth{\frac{\alpha_\liq}{Y_\liq}}^{2/3}z_\sliq,
\end{multline}
where we recall that $Y_\liq = Y_\lliq + Y_\sliq$, $Y_\gas = 1-Y_\liq$ and $\alpha_\liq = 1-\alpha_\gas$ as well as the definition $\Sigma_\sliq = \rho z_\sliq / \rho_\liq^{2/3}$ . After some tedious calculations, we then obtain the following Gibbs identity for the system
\begin{multline}
\rho\mathrm{d}\Etot = \pth{g_\liq - g_\gas - \frac{2}{3}\sigma\frac{\Sigma_\sliq}{\alpha_\liq \rho_\liq}}\rho\mathrm{d}Y_\lliq + \pth{g_\liq - g_\gas - \frac{2}{3}\sigma\frac{\Sigma_\sliq}{\alpha_\liq \rho_\liq}}\rho\mathrm{d}Y_\sliq + \rho\vel\cdot\mathrm{d}\vel \\
+ \pth{p_\liq - p_\gas - \frac{2}{3}\sigma\frac{\Sigma_\sliq}{\alpha_\liq}}\mathrm{d}\alpha_\gas + \sigma\frac{\w}{|\w|}\cdot\mathrm{d}\w + \sigma\Sigma_\sliq \frac{\mathrm{d}z_\sliq}{z_\sliq} \\
 + \pth{\frac{1}{2}\vel^2 + Y_\liq g_\liq + Y_\gas g_\gas + \frac{1}{3}\frac{\sigma}{\rho}\Sigma_\sliq -\Etot }\mathrm{d}\rho, \label{eq:Gibbs_two_scale}
\end{multline}
where $g_\flat = f_\flat + p_\flat / \rho_\flat$ denotes the Gibbs free energy also called free enthalpy \cite{callen:1985}, for $\flat =\gas,\liq$.

The two-scale system with source terms \eqref{syst:two_scale_model} may be expressed as follows
\begin{subequations}\label{syst:two_scale_source_terms_primitive}
\begin{align}
\Dt\alpha_\gas  & = R_{\alpha_\gas},\\
\Dt z_\sliq  & = R_{z_\sliq},\\
\rho\Dt Y_\lliq & =  R_{m_\lliq},\\
\rho\Dt Y_\sliq & =  R_{m_\sliq},\\
\partial_t\rho + \nabla\cdot\pth{\rho\vel} & = 0,\\
\rho\Dt\vel + \nabla\cdot\pth{\peff\Id -\sigma\bm{\Omega}} & = \bm{R}_{\rho\vel},
\end{align}
with $R_{m_\sliq} = - R_{m_\lliq}$, and to which we adjoin the evolution equation for $\w$, which at this stage is considered to be an independent variable
\begin{equation}
\Dt\w + \pth{\nabla\vel}\w = \bm{R}_{\w}.
\end{equation}
\end{subequations}
The equivalence with system \eqref{syst:two_scale_model} then results from the fact that
\begin{equation}
R_{\alpha_\lliq} = \Dt\alpha_\lliq = \Dt\pth{\frac{Y_\lliq}{Y_\lliq+Y_\sliq}(1-\alpha_\gas)} = \frac{1}{\rho_\liq}R_{m_\lliq} - \frac{Y_\lliq}{Y_\liq}R_{\alpha_\gas},
\end{equation}
such that $R_{\alpha_\gas}$ is given by
\begin{equation}
R_{\alpha_\gas} = \frac{1}{\rho_\liq}R_{m_\lliq} - \frac{Y_\liq}{Y_\lliq}R_{\alpha_\lliq}.
\end{equation}
Moreover, in order to preserve $\w = \nabla\alpha_\lliq$, we set
\begin{equation}
\bm{R}_{\w} = \nabla\pth{R_{\alpha_\lliq}},
\end{equation}
such that if the initial conditions satisfy $\w=\nabla\alpha_\lliq$, then it will remain so at all times.

Using the Gibbs identity \eqref{eq:Gibbs_two_scale} and system \eqref{syst:two_scale_source_terms_primitive} then allows the derivation of the entropy equation \eqref{eq:dissipative_total_energy_balance}. The term proportional to $\mathrm{d}\w$ in \eqref{eq:Gibbs_two_scale} then yields a contribution in the entropy equation which we manipulate as follows
\begin{equation}
\begin{split}
\sigma\frac{\w}{|\w|}\cdot\bm{R}_{\w} & = \sigma\frac{\w}{|\w|}\cdot\nabla\pth{R_{\alpha_\lliq}}, \\
& = \nabla\cdot\pth{\sigma\frac{\w}{|\w|}R_{\alpha_\lliq}} - \nabla\cdot\pth{\sigma\frac{\w}{|\w|}}R_{\alpha_\lliq}, \\
& = \nabla\cdot\pth{\sigma\frac{\nabla\alpha_\lliq}{|\nabla\alpha_\lliq|}R_{\alpha_\lliq}} + \sigma H R_{\alpha_\lliq}.
\end{split}
\end{equation}
In particular, it yields the conservative contribution related to the source $R_{\alpha_\lliq}$ in the entropy flux and the contribution of the large-scale curvature $H$ in the entropy production terms.

\section{Bound-preserving dual-time stepping algorithm for the relaxation operator}\label{app:relax_algo}

In this appendix, we describe the restrictions imposed on $\Delta\tau^{k}$ for the dual-time stepping procedure introduced in Section \ref{ssec:num_method}. More specifically, we require that $\alpha_{\lliq}^{k+1} \in (0,1)$, $m_{\lliq}^{k+1} > 0$, and that the velocity amplitude decreases. Note that no restriction is imposed by $z_{\sliq}$, since the source term on $\Sigma_{\sliq}$ is always positive, nor by $\alpha_{\sliq}$, due to the relation $\alpha_{\sliq} = \frac{\alpha_{\lliq} m_{\sliq}}{m_{\lliq}}$. Indeed, $m_{\sliq}$ is increasing, ensuring positivity, while the mass transfer is deactivated for $\alpha_{\sliq} < \alpha_{\sliq,\mathrm{max}}$.

Starting with the stability condition on $\rho\vel$, we notice from \eqref{eq:dual_vel} that
\begin{equation}
	\vel^{k+1} =  \brck{1 - \Delta\tau^{k}\frac{\sigma\alpha_{\lliq}^{k}(\Delta H)^{k}}{\rho|\vel^{k}|^{2}}\sigma\pth{\frac{\Savg}{\Vavg} - \Hmax}}\vel^{k}.
\end{equation}
Hence $\vel^{k+1}$ is of the form $\vel^{k+1} = \nu^{k}\Delta\tau^{k}\vel^{k}$ with $\nu^{k}\Delta\tau^{k} \in (-\infty, 1]$. We then impose the restriction $\nu^{k}\Delta\tau^{k} \in [0,1]$, which ensures a decrease in the kinetic energy, and prevents the velocity field from locally reversing its direction. This yields the follwoing restriction on $\Delta\tau$
\begin{equation}\label{eq:tau_max_vel}
	\Delta\tau^{k+1} \le \frac{\rho|\vel^{k}|^{2}}{\sigma\alpha_{\lliq}^{k}(\Delta H)^{k}\sigma\pth{\frac{\Savg}{\Vavg} - \Hmax}} =: \Delta\tau^{k+1}_{\rho\vel,\mathrm{max}}
\end{equation}
For the positivity of $m_{\lliq}^{k+1}$, we have the following condition from \eqref{eq:dual_ml}
\begin{equation}\label{eq:tau_max_ml}
	m_{\lliq}^{k+1} \ge 0 \iff \Delta\tau^{k+1} \le \frac{1}{\sigma(\Delta H)^{k}} =: \Delta\tau^{k+1}_{m_{\lliq},\mathrm{max}}.
\end{equation}
Finally, for the stability of $\alpha_{\ell}$, we have the following condition,
\begin{equation}\label{eq:bound_pres_alpha}
	-\lambda\alpha_{\lliq}^{k} \le \alpha_{\lliq}^{k + 1} -\alpha_{\lliq}^{k} \le \lambda\pth{1 - \alpha_{\lliq}^{k}}.
\end{equation}
Relation \eqref{eq:bound_pres_alpha} ensures that the next iteration $\alpha_{\lliq}^{k+1}$ does not get closer than a fraction $\lambda$ of the distance that separated $\alpha_{\lliq}^{k}$ from the boundaries of (0, 1). Starting from \eqref{eq:dual_alphal}, we first restrict the time step so that its denominator is positive. To do so, whenever $\pth{\frac{\partial\mathcal{F}}{\partial\alpha_\lliq}}^k>0$, we add the restriction 
\begin{equation}
\Delta\tau^k \leq \frac{\lambda}{\pth{\frac{\partial\mathcal{F}}{\partial\alpha_\lliq}}^k},
\end{equation} 
so that relation \eqref{eq:bound_pres_alpha} is equivalent to
\begin{equation}
	\mathcal{P}_{1}\pth{\Delta\tau^{k}} \le 0, \quad \text{and} \quad
	\mathcal{P}_{2}\pth{\Delta\tau^{k}} \ge 0,
\end{equation}
with
\begin{equation}
	\mathcal{P}_{1}(X) = a X^{2} + b_{1}X + d_{1}, \quad  \mathcal{P}_{2}(X) = a X^{2} + b_{2}X + c_{2},
\end{equation}
and
\begin{subequations}
\begin{align}
	a &= -\sigma(\Delta H)^{k}m_{\lliq}^{k}\pth{\pth{\pad{\mathcal{F}}{m_{\lliq}}}^{k} - \pth{\pad{\mathcal{F}}{m_{\sliq}}}^{k} - \pth{\pad{\mathcal{F}}{z_{\sliq}}}^{k}\frac{\Savg}{\Vavg}\frac{z_{\sliq}^{k}}{\Sigma_{\sliq}^{k}}\frac{1}{\rho_{\liq}^{k}}}, \\
	b_{1} &= \mathcal{F}^{k} + \lambda\pth{1 - \alpha_{\lliq}^{k}}\pth{\pad{\mathcal{F}}{\alpha_{\ell}}}^{k}, \\
	b_{2} &= \mathcal{F}^{k} - \lambda\alpha_{\lliq}^{k}\pth{\pad{\mathcal{F}}{\alpha_{\ell}}}^{k}, \\
	d_{1} &= -\lambda (1 - \alpha_{\ell}^{k}), \quad  d_{2} = \lambda\alpha_{\ell}^{k}.
\end{align}
\end{subequations}
For the first condition $\mathcal{P}_{1}\pth{\Delta\tau^{k}} \le 0$, its validity depends on the sign of the discriminant $\Delta_{1}$ of the second-order polynomial $\mathcal{P}_{1}$. More specifically,
\begin{itemize}
	\item if $\Delta_{1} < 0$, the condition is always satisfied as $d_{1} < 0$ and the bound preservation of $\alpha_{\ell}$ does not introduce any supplementary restriction on $\Delta\tau^{k}$;
	\item if $\Delta_{1} > 0$, $\Delta\tau^{k}$ is restricted by either the first root of $\mathcal{P}_{1}$ when $a < 0$ or the second root when $a > 0$.
\end{itemize}
An analogous discussion can be conducted for the second condition $\mathcal{P}_{2}\pth{\Delta\tau^{k}} \ge 0$, so that one can define a maximal step ratio $\Delta\tau^{k}_{\alpha_{\ell}, \mathrm{max}}$ defined by the minimal bound enforced on $\Delta\tau^{k}$ by these two conditions.

Overall, the fictitious time step $\Delta\tau^{k}$ used for the dual-time stepping integration in \eqref{eq:dual_ml}-\eqref{eq:dual_vel} is defined as
\begin{equation}
	\Delta\tau^{k} = \min\pth{\lambda\Delta\tau^{k}_{\rho\vel, \mathrm{max}}, \lambda\Delta\tau^{k}_{m_{\ell}, \mathrm{max}},  \Delta\tau^{k}_{\alpha_{\ell}, \mathrm{max}}}.
\end{equation}
Here, the factor $\lambda$ is employed to enhance robustness; in our simulations, we set $\lambda = 0.9$.

\end{appendices}

\end{document}